\documentclass[a4paper,12pt]{article}

\usepackage[margin=20mm]{geometry}

\usepackage[T1]{fontenc}
\usepackage[utf8]{inputenc}
\usepackage[english]{babel}
\usepackage{lmodern}
\usepackage{microtype}

\usepackage{amsmath,amssymb,mathtools}
\usepackage{hyperref}
\hypersetup{unicode=true,
    colorlinks=true,
    linkcolor=blue, 
    urlcolor=blue, 
    citecolor=blue}
\usepackage{graphicx}

\usepackage{authblk}

\newcommand{\ramuno}{\mathrm{i}\mkern1mu}
\newcommand{\jacob}{\mat J}
\newcommand{\baseqn}{F}
\newcommand{\basvec}{u}
\newcommand{\fulldim}{{D_u}}
\newcommand{\imdim}{{m}}
\newcommand{\xvar}{x}
\newcommand{\yvar}{y}
\newcommand{\tqr}{T_\text{QR}}
\newcommand{\transp}{\text{T}}
\newcommand{\mat}[1]{\mbox{\boldmath{$\mathrm{#1}$}}}
\renewcommand{\vec}[1]{\mbox{\boldmath{$#1$}}}
\newcommand{\bkwvec}{\vec{\varphi}^-}
\newcommand{\fwdvec}{\vec{\varphi}^+}

\newcommand{\bkwmat}{\mat{\Phi}^-} 
\newcommand{\fwdmat}{\mat{\Phi}^+}
\newcommand{\bkwandfwdmat}{\mat{\Phi}^\pm}
\newcommand{\imanif}{\mathcal M}
\newcommand{\idntmat}{\mat{I}}
\newcommand{\dualfwdmat}{\widetilde{\mat{\Phi}}^+}
\newcommand{\longitdev}{\vec u}
\newcommand{\longitcomp}{\vec w}
\newcommand{\transvcomp}{\vec v}
\newcommand{\residual}{\vec e_1}
\newcommand{\deltavecx}{\delta \vec{x}}
\newcommand{\projlongit}{\mat R_{\ell}}
\newcommand{\projtransv}{\mat R_{\text{t}}}
\newcommand{\projgeneric}{\mat R}
\newcommand{\imfunc}{h}
\newcommand{\diffoperat}{D}
\newcommand{\mycolon}{\,\text{:}\,}
\newcommand{\espace}{\mathcal{E}}
\newcommand{\fspace}{\mathcal{F}}
\newcommand{\matimage}{\operatorname{im}}
\newcommand{\matkernel}{\operatorname{ker}}

\title{A two-point test for inertial manifolds in chaotic reaction--diffusion
  chains}

\author[1]{Pavel V. Kuptsov%
  \thanks{
    Email:
      \href{mailto:kupav@mail.ru}{\texttt{kupav@mail.ru}}.
    ORCID:
      \href{https://orcid.org/0000-0003-2685-9828}{0000-0003-2685-9828}. 
    Permanent address:
      Kotelnikov Institute of Radio-Engineering and Electronics of Russian
      Academy of Sciences, Saratov Branch, 38 Zelenaya str.,
      Saratov 410019, Russia
  }
}

\affil[1]{HSE University, 25/12 Bolshaya Pecherskaya str., Nizhny Novgorod
  603155, Russia}

\date{\today}

\begin{document}
\maketitle

\begin{abstract}
  We propose a numerical two-point test for estimating the dimension of inertial
  manifolds in chaotic dynamical systems.  While the previously developed angle
  test examines the hyperbolic separation of subspaces spanned by covariant
  Lyapunov vectors, the proposed method examines their consistency with the
  local nonlinear geometry of the attractor. Using the tangent subspaces at two
  nearby trajectory states, we account for the leading quadratic contribution to
  the deviation from the tangent space.  For a sufficiently smooth inertial
  manifold, the resulting residual is expected to scale at least cubically with
  the distance between the states. The method requires no explicit computation
  of covariant Lyapunov vectors and can be implemented using orthogonal Lyapunov
  vectors. We apply the test to three chaotic reaction-diffusion chains
  consisting of Stuart-Landau oscillators, van der Pol oscillators, and
  Brusselators. In all three cases, the dimension estimates are in good
  agreement with those obtained using the angle test. The proposed test also
  reproduces finer features of the dependence of the diagnostic quantities on
  the trial dimension. A comparison of the three systems reveals that neither a
  low attractor dimension nor a nonsingular diffusion operator necessarily
  implies a low-dimensional inertial manifold. The two-point test provides
  additional numerical evidence for the existence of inertial manifolds based on
  their local geometry and serves as a complementary tool to the angle test.
\end{abstract}

\section{Introduction}

Spatially extended dissipative dynamical systems are often described by partial
differential equations (PDEs) involving infinitely many degrees of
freedom. Nevertheless, their long-term dynamics may be governed by a relatively
small number of effective degrees of freedom. A rigorous mathematical framework
for describing this phenomenon is provided by the theory of inertial manifolds
\cite{FoiasSellTemam1988,FoiasSellTiti1989,Zelik2014,Zelik2023}.  An inertial
manifold is a finite-dimensional, positively invariant, exponentially attracting
manifold that contains the global attractor. Under appropriate conditions, the
dynamics on such a manifold can be described by a finite system of ordinary
differential equations, commonly referred to as an inertial form. Thus, the
existence of an inertial manifold provides a mathematical justification for the
finite-dimensional reduction of an infinite-dimensional dynamical system.

From a theoretical perspective, the concept of inertial manifolds establishes a
connection between the theory of dissipative PDEs and finite-dimensional
dynamical systems.  It also provides a way to characterize the effective
dimensionality of complex dynamics. Unlike the fractal dimension of a chaotic
attractor, the dimension of an inertial manifold characterizes the dimension of
a manifold that accommodates the attractor and its dynamics.  From a practical
perspective, knowledge of the dimension and geometry of an inertial manifold is
valuable for constructing reduced-order models, developing efficient numerical
schemes, predicting spatiotemporal dynamics, and designing control
strategies. Both conventional numerical techniques and modern machine learning
approaches can benefit from a representation of the system in terms of a reduced
set of dynamical variables \cite{FoiasComputation1988,LinotGraham2020,
  LinotGraham2022,LinotControl2022}.

The analytical theory of inertial manifolds has been extensively developed since
the introduction of the concept in Ref.~\cite{FoiasSellTemam1988}. One of the
principal approaches to establishing their existence is based on the spectral
gap condition. For an abstract semilinear parabolic equation of the form
\begin{equation}
  \dot{u}+Au=F(u),
\end{equation}
where $A$ is a positive self-adjoint operator with compact inverse and $F$ is a
globally Lipschitz continuous nonlinearity with Lipschitz constant $L$, a
sufficient condition for the existence of an $m$-dimensional inertial manifold
is
\begin{equation}
  \lambda_{m+1}-\lambda_m>2L,
\end{equation}
where $\lambda_j$ are the eigenvalues of $A$ arranged in nondecreasing order
\cite{Zelik2014,Zelik2023}.  This condition relates the possibility of
finite-dimensional reduction to the separation of the characteristic decay rates
of the linear part of the system and the strength of its nonlinear interactions.

Considerable progress has been made in extending the theory beyond the classical
spectral gap condition. In particular, the spatial averaging principle
introduced by Mallet-Paret and Sell and subsequently developed in a number of
studies allows the existence of inertial manifolds to be established under less
restrictive spectral conditions
\cite{MalletParetSell1988,KostiankoLiSunZelik2022}.  At the same time,
counterexamples demonstrate that the existence of a finite-dimensional global
attractor does not necessarily imply the existence of a smooth
finite-dimensional inertial manifold \cite{EdenZelikKalantarov2013}.  A
comprehensive discussion of the analytical approaches, their limitations, and
open problems can be found in the reviews by Zelik \cite{Zelik2014,Zelik2023}.

Although analytical methods provide rigorous conditions for the existence of
inertial manifolds, their application to particular dynamical systems may be
difficult.  Moreover, the dimension guaranteed by an existence theorem need not
be the lowest possible dimension of an inertial manifold. The geometric
structure of the manifold may also remain largely unknown.  These difficulties
motivate the development of numerical methods that can provide complementary
information about the existence, dimension, and geometry of inertial manifolds
in specific dynamical regimes.

An important class of such methods is based on the analysis of covariant
Lyapunov vectors (CLVs), which characterize dynamically distinguished directions
in the tangent space of a system \cite{GinCLV,WolfCLV,CLV2012}. In
Refs.~\cite{EffDim,HypDecoup}, it was shown numerically that the tangent space
of several spatially extended dissipative systems can be decomposed into two
hyperbolically separated subspaces. The first subspace is spanned by a finite
set of CLVs associated with the largest Lyapunov exponents. These vectors,
referred to as physical modes, are dynamically entangled with each other. The
remaining CLVs, referred to as spurious modes, are associated with strongly
contracting directions and are separated from the physical modes.  This
observation led to the conjecture that the physical modes span the tangent space
of an inertial manifold, whereas the spurious modes describe the decay of
perturbations transverse to it. Accordingly, the number of physical modes
provides an estimate of the inertial manifold dimension.

The separation between physical and spurious modes can be investigated by
analyzing the angles between individual CLVs and between the subspaces they
span, as well as by examining the ordering of finite-time growth rates
\cite{EffDim,HypDecoup}.  An improved numerical approach was recently proposed
in Ref.~\cite{Kuptsov2026}. It is based on the computation of the smallest angle
between the subspace spanned by the first $m$ CLVs and that spanned by the
remaining CLVs. By employing a fast numerical technique originally developed for
testing the hyperbolicity of chaotic dynamics \cite{FastHyp12}, this approach
avoids the explicit computation of individual CLVs and substantially reduces the
computational and memory requirements of the analysis.

Other numerical approaches have also been developed. In Ref.~\cite{Ding2016},
the inertial manifold dimension of the Kuramoto-Sivashinsky equation was
estimated using unstable periodic orbits embedded in the chaotic attractor. The
obtained estimate agreed with the number of physical modes identified by the CLV
analysis. Artificial neural networks, particularly autoencoders, have also been
employed to estimate the effective dimension of chaotic dynamics and to
construct low-dimensional representations of states on the attractor
\cite{Aedim19,LinotGraham2020}.

Despite their efficiency, methods based on the hyperbolic separation of CLVs
have an intrinsic limitation. They characterize the dynamics of infinitesimal
perturbations and, therefore, provide information about the local dynamical
structure of the tangent space. However, the existence of a hyperbolically
separated tangent subspace does not, by itself, establish that this subspace is
tangent to a sufficiently smooth manifold containing the attractor. Furthermore,
numerical estimates of the angles obtained along finite trajectories cannot
rigorously establish their uniform separation from zero. It is therefore
desirable to complement the angle-based analysis with numerical tests that
directly examine the consistency between the geometry of the attractor and the
tangent subspaces identified by the Lyapunov analysis.

An important step in this direction was made by Yang and Radons
\cite{GeomInertManif}, who proposed the Lyapunov projection method. They
considered finite-amplitude displacements between nearby states on a chaotic
attractor and analyzed the errors of their orthogonal projections onto subspaces
spanned by the leading Lyapunov vectors. If such a subspace contains the tangent
space of a sufficiently smooth inertial manifold, the projection error is
expected to decrease at least quadratically with decreasing distance between the
states. In contrast, if some tangent directions are missing, a contribution of
the first order generally remains. A transition between these scaling regimes
can thus be used to estimate the inertial manifold dimension. This method
provides a geometric complement to the analysis of the hyperbolic separation of
Lyapunov modes.

The Lyapunov projection method uses the tangent subspace at only one of the two
states involved in each projection. Consequently, the leading contribution to
the projection error for a correctly identified tangent space is generally
associated with the local quadratic curvature of the manifold. However,
additional geometric information is available from the tangent subspace at the
second state. Taking this information into account makes it possible to
compensate for the quadratic contribution to the projection error without
explicitly reconstructing the local curvature tensor.

In this paper, we propose a numerical approach, referred to as the
\emph{two-point test}, which exploits the geometric information available at
both states.  For a pair of nearby states on a chaotic attractor, we construct
an oblique decomposition of their displacement into components tangent and
transverse to a hypothetical inertial manifold. The variation of the tangent
subspace between the two states is then used to compensate for the leading
quadratic contribution to the transverse component. If the states belong to a
$C^3$-smooth manifold and the identified subspaces coincide with its tangent
spaces, the resulting residual is at most of the third order in the magnitude of
the tangential displacement. This scaling property provides a criterion for
testing the geometric consistency of the candidate tangent subspaces and
estimating the dimension of the hypothetical inertial manifold.

The two-point test does not require the explicit computation of individual CLVs
or the reconstruction of a local nonlinear manifold. It is intended to
complement, rather than replace, the angle-based analysis. Since inertial
manifolds are not necessarily $C^3$-smooth \cite{KostiankoZelik2024}, and since
local geometric consistency alone does not establish invariance and exponential
attraction, the proposed test should not be regarded as a rigorous criterion for
the existence or nonexistence of an inertial manifold. Instead, it provides
additional numerical evidence concerning the existence of a sufficiently smooth
inertial manifold of a given dimension. We investigate the performance of the
proposed approach using examples of chaotic reaction--diffusion chains and
compare the obtained dimension estimates with those provided by the angle-based
method.

The paper is organized as follows. Section~\ref{sec:method-of-angles} briefly
reviews the theory of covariant Lyapunov vectors and the principles of the angle
method for estimating the dimension of inertial manifolds.  In
Secs.~\ref{sec:chain-init-cond} and~\ref{sec:lyap-init-cond}, we discuss how to
initialize the system state and the perturbation vectors to ensure reliable
numerical results. Sections~\ref{sec:two-point-math}
and~\ref{sec:two-point-numeric} present the mathematical foundations of the
two-point test and its efficient numerical implementation.  In
Sec.~\ref{sec:two-point-apps}, we apply both the angle method and the two-point
test to chaotic reaction--diffusion chains and compare the resulting estimates
of their inertial manifold dimensions. Finally, in Sec.~\ref{sec:conclusion},
we summarize our main findings.

\section{\label{sec:method-of-angles}Estimation of an inertial manifold
  dimension via angles between covariant Laypunov subspaces}

In this section, we briefly review the method proposed in~\cite{Kuptsov2026} for
estimating the dimension of an inertial manifold by analyzing angles between
subspaces spanned by covariant Lyapunov vectors (CLVs). This method builds on
earlier studies of hyperbolic splitting in spatially extended dissipative
systems~\cite{EffDim,HypDecoup}.

Consider a system governed by a set of $\fulldim$ ordinary differential
equations,
\begin{equation}
  \label{eq:basic-common}
  \dot\basvec=\baseqn(\basvec, t) 
\end{equation}
The variational equation describing the evolution of perturbation vectors
tangent to a reference orbit $\basvec(t)$ is
\begin{equation}
  \label{eq:linear-common}
  \dot\xvar=\jacob(t)\xvar,
\end{equation}
where $\basvec,\xvar\in \mathbb{R}^\fulldim$ represent the state and perturbation
vectors, respectively, and $\jacob(t)\in \mathbb{R}^{\fulldim \times \fulldim}$
denotes the Jacobian matrix. The notation $\jacob(t)$ signifies that this matrix
in general case can depend on both time $t$ and the state $\basvec(t)$. When
$\baseqn$, and consequently $\jacob$, exhibit an explicit dependence on $t$, the
system is nonautonomous.

The described approach is based on alternating steps of evolving and
orthonormalizing a set of tangent vectors, as originally proposed
by~\cite{Benettin80_1,Benettin80_2,Shimada79} for computing Lyapunov exponents.
The procedure begins by propagating a set of perturbation vectors along the
system's trajectory. At each time step $\tqr=t_{n+1}-t_n$, the variational
equation~\eqref{eq:linear-common} is integrated, followed by orthonormalization
of the resulting vectors using the Gram–Schmidt procedure or another QR
factorization method. The step size $\tqr$ can be chosen freely, provided it is
not so large as to compromise numerical accuracy or cause overflows or
underflows. After a sufficiently long transient, the resulting orthonormal
vectors approach the backward Lyapunov vectors $\bkwvec_i(t_n)$. The term
``backward'' reflects the fact that these vectors are determined by the
evolution of perturbations from the distant past. They are also commonly
referred to as Gram–Schmidt vectors. Proceeding with the algorithm, one obtains
these backward vectors at successive trajectory points $t_n$.

The backward Lyapunov vectors are ordered according to the Lyapunov exponents,
and this ordering has a natural geometric interpretation. The first backward
Lyapunov vector $\bkwvec_1(t)$ represents the dominant direction of
tangent-space evolution, associated with the largest Lyapunov exponent
$\lambda_1$. Under forward evolution, the directions of almost all perturbation
vectors asymptotically align with $\bkwvec_1(t)$.  The first two backward
Lyapunov vectors, $\bkwvec_1(t)$ and $\bkwvec_2(t)$, span a two-dimensional
subspace toward which the planes generated by almost all pairs of linearly
independent perturbation vectors converge. The areas of infinitesimal
parallelograms spanned by such pairs grow or decay asymptotically at an
exponential rate given by $\lambda_1+\lambda_2$, where $\lambda_2$ is the second
Lyapunov exponent.  Similarly, the subspaces generated by almost all triples of
linearly independent perturbation vectors converge toward the subspace spanned
by the first three backward Lyapunov vectors, $\bkwvec_1(t)$, $\bkwvec_2(t)$,
and $\bkwvec_3(t)$. The corresponding infinitesimal volumes grow or decay
asymptotically at an exponential rate given by
$\lambda_1+\lambda_2+\lambda_3$. This construction naturally extends to
higher-dimensional subspaces.

Note that the above description assumes that all Lyapunov exponents are
distinct. In the presence of degenerate Lyapunov exponents, the corresponding
backward Lyapunov vectors are not uniquely defined within their associated
subspaces. See~\cite{CLV2012} for further details.

By construction, the $k$th backward Lyapunov vector cannot be computed
independently of the preceding ones. Its computation requires propagating and
orthonormalizing the first $k$ tangent vectors simultaneously.

A similar iterative orthonormalization procedure can be performed backward in
time to obtain the forward Lyapunov vectors $\fwdvec_i(t_n)$. These vectors
form an orthonormal set determined by the evolution of perturbations from the
distant future and are associated with the Lyapunov exponents.

There are two approaches to computing these vectors. The most straightforward
one is to integrate the original variational equation~\eqref{eq:linear-common}
backward in time, periodically orthonormalizing the perturbation vectors. Since
time reversal changes the signs of the Lyapunov exponents, the smallest exponent
of the original system becomes the largest in backward time and thus dominates
the evolution. Consequently, the forward Lyapunov vectors are obtained in
reverse order: first $\fwdvec_\fulldim(t_n)$, then $\fwdvec_{\fulldim-1}(t_n)$,
and so on.

An alternative approach is to compute the forward Lyapunov vectors by
integrating the adjoint variational equation backward in time, with periodic
orthonormalization~\cite{CLV2012}:
\begin{equation}
  \label{eq:adjoint-common}
  \dot\yvar=-\jacob^*(t)\yvar.
\end{equation}
Here $\jacob^*(t)$ denotes the adjoint of the Jacobian matrix $\jacob(t)$ with
respect to the chosen inner product. By definition, for arbitrary vectors $a$
and $b$, the adjoint satisfies
$\langle \jacob^*(t)a,b\rangle=\langle a,\jacob(t)b\rangle$.  For the standard
Euclidean inner product $\langle a,b\rangle=b^\transp a$ on a real vector space,
the adjoint is simply the transpose, $\jacob^*(t)=\jacob^\transp(t)$, where the
superscript ``$\transp$'' denotes transposition. Further discussion of the adjoint
variational equation in the context of Lyapunov analysis can be found
in~\cite{HypDelay2016,HypManyDelay2018}.

Backward integration of the adjoint variational equation yields the original
Lyapunov spectrum and allows the forward Lyapunov vectors to be computed in
their natural order~\cite{CLV2012}. In particular, the first vector
$\fwdvec_1(t_n)$, associated with the largest Lyapunov exponent $\lambda_1$,
emerges first.

As with backward Lyapunov vectors, the $k$th forward Lyapunov vector cannot be
computed independently of the other vectors. When using the adjoint variational
equation~\eqref{eq:adjoint-common}, its computation requires propagating and
orthonormalizing the first $k$ vectors simultaneously. In contrast, when
integrating the original variational equation~\eqref{eq:linear-common} backward
in time, one needs to propagate and orthonormalize $\fulldim-k+1$ tangent
vectors.

In what follows, we define the matrices $\bkwmat_k(t)$ and $\fwdmat_k(t)$, whose
columns are the first $k$ backward and forward Lyapunov vectors, respectively:
\begin{align}
  \label{eq:bkwmat}
  \bkwmat_k(t)&=[\bkwvec_1(t),\ldots,\bkwvec_k(t)],\\
  \label{eq:fwdmat}
  \fwdmat_k(t)&=[\fwdvec_1(t),\ldots,\fwdvec_k(t)].
\end{align}
Backward and forward Lyapunov vectors can be used to compute covariant Lyapunov
vectors (CLVs), as described in~\cite{CLV2012}. For our purposes, however, the
CLVs need not be computed explicitly. Instead, we consider the subspaces spanned
by these vectors. As shown in~\cite{CLV2012}, the columns of $\bkwmat_k(t)$ span
the same subspace as the first $k$ CLVs, whereas the columns of $\fwdmat_k(t)$
span the orthogonal complement of the subspace spanned by the remaining
$\fulldim-k$ CLVs.

As demonstrated in~\cite{EffDim,HypDecoup}, the tangent space of various
spatially extended dissipative systems exhibits a hyperbolic splitting into two
subspaces: one spanned by dynamically entangled physical modes and the other by
strongly damped spurious modes. This splitting was investigated by analyzing
pairwise angles between covariant Lyapunov vectors
(CLVs)~\cite{EffDim}. However, even if the angles between individual CLVs from
different groups remain bounded away from zero, the minimum angle between the
subspaces they span may approach zero. Therefore, the minimum principal angle
between the subspaces provides a more appropriate measure of their geometric
separation. This approach was employed in~\cite{HypDecoup}, where the angles
between subspaces were computed using explicitly constructed CLVs.

More recently, a computationally efficient method that avoids the explicit
computation of CLVs was proposed in~\cite{Kuptsov2026}. Let $\theta_k(t)$ denote
the minimum principal angle between the subspaces spanned by the first $k$ CLVs
and the remaining $\fulldim-k$ CLVs. As discussed above, the columns of
$\bkwmat_k(t)$ span the former subspace, whereas the columns of $\fwdmat_k(t)$
span the orthogonal complement of the latter. Thus, $\theta_k(t)$ is
complementary to the maximum principal angle between the subspaces spanned by
these two matrices. The cosines of the principal angles between these subspaces
are given by the singular values of the matrix~\cite{GolubLoan}
\begin{equation}
  \label{eq:matrix-p-for-angles}
  \mat{P}_k(t)=[\fwdmat_k(t)]^\transp\bkwmat_k(t).
\end{equation}
Let $\sigma_k(t)$ denote the smallest singular value of this matrix. Then
$\sigma_k(t)=\cos(\pi/2-\theta_k(t))=\sin\theta_k(t)$, and hence
\begin{equation}
  \label{eq:subspace-angle}
  \theta_k(t)=\arcsin\sigma_k(t).
\end{equation}

Assume that moving along a system trajectory we want to check the angles between
the subspaces of the first $k$ and the remaining $\fulldim-k$ CLVs for
$k=1,2,\ldots n$, where $n\leq \fulldim$. First, we compute along the trajectory
and store the matrices $\bkwmat_n(t)$ and $\fwdmat_n(t)$ as described
above. Then we compute the matrix $\mat{P}_n(t)$, see Eq.~\eqref{eq:matrix-p-for-angles}),
and consider the sequence of its upper-left square submatrices
$\mat P_{[1\mycolon k,1\mycolon k]}(t)$ for $k=1,2,\ldots, n$. The desired
sequence of angles between successive tangent subspaces is then computed
according to Eq.~\eqref{eq:subspace-angle} using the singular values of
$\mat P_{[1\mycolon k,1\mycolon k]}(t)$.

Note that a similar idea underlies the hyperbolicity and pseudohyperbolicity
test for chaotic systems, which is based on verifying an angle
criterion~\cite{FastHyp12,CLV2012,HypDelay2016,HypManyDelay2018,PsHyp2018}.

\section{\label{sec:chain-init-cond}Specifying initial conditions for oscillator
  chains}

In this paper, we consider high-dimensional chains with local two-dimensional
dynamics~\eqref{eq:generic-form} that may exhibit multistability. Although a
systematic investigation of this phenomenon is beyond the scope of the present
study, different initial conditions may lead to different attractors. Therefore,
reproducing the reported dynamical regimes requires specifying the initial
conditions for each simulation. Rather than explicitly listing all their
components, we generate them using a simple, fully specified pseudorandom number
generator and report the corresponding seed.

We employ the Park–Miller ``minimal standard'' pseudorandom number
generator~\cite{ParkMillerRandom}, defined by
\begin{equation}
  \label{eq:park-miller-random}
    s_{n+1}=(16807 s_n)\bmod 2147483647,\qquad
    u_n={s_n} / {2147483647},
\end{equation}
where $n=0,1,\ldots$ in the first equation and $n=1,2,\ldots$ in the
second. Here $s_0$ is the seed, which must satisfy $1\le s_0\le 2147483646$. For
a given seed, the generator produces a deterministic sequence of pseudorandom
numbers $u_n\in(0,1)$.

In our implementation, we store $s_n$ as a 32-bit unsigned integer and $u_n$ as
a 64-bit floating-point number. The multiplication $16807s_n$ is performed using
64-bit unsigned integer arithmetic to avoid overflow before taking the
remainder. Table~\ref{tab:park-miller-values} lists the first five values
generated with the seed $s_0=1$.

\begin{table}
  \caption{\label{tab:park-miller-values}First five values generated by the
    Park–Miller pseudorandom number generator with $s_0=1$.}
  \centering
  \begin{tabular}{rrr}
    $n$ & $s_n$ & $u_n$ \\
    \hline
    1 & 16807 & 0.0000078264 \\
    2 & 282475249 & 0.1315377881 \\
    3 & 1622650073 & 0.7556053222 \\
    4 & 984943658 & 0.4586501319 \\
    5 & 1144108930 & 0.5327672374 \\
  \end{tabular}
\end{table}

For each simulation, we specify the seed $s_0$ and use the generated
pseudorandom numbers to set the initial conditions of a chain of $N$ oscillators
as
\begin{equation}
  \label{eq:park-miller-initial}
  x_j(0)=2u_{2j-1}-1,\qquad
  y_j(0)=2u_{2j}-1,\qquad j=1,\ldots,N.
\end{equation}
Thus, all initial values lie in the interval $(-1,1)$ and can be reproduced from
the specified seed.

For each system considered below, we first compute the largest Lyapunov exponent
$\lambda_1$ for a set of initial conditions generated using different seeds
$s_0$. We then select the seed that yields the highest value of $\lambda_1$
among those tested and use the corresponding initial conditions in the
subsequent analysis.

\section{\label{sec:lyap-init-cond}Initialization of perturbation vectors for
  faster convergence of Lyapunov iterations}

According to Oseledets' multiplicative ergodic theorem~\cite{Oseled}, the
long-time tangent dynamics admits a splitting into Lyapunov subspaces. In
numerical computations, backward and forward Lyapunov vectors are obtained by
integrating the variational equation forward in time or the adjoint variational
equation backward in time, respectively, with periodic orthonormalization. For
generic initial sets of perturbation vectors, these iterations asymptotically
converge to the corresponding Lyapunov directions, provided the relevant
Lyapunov exponents are distinct.

In practice, a discarded initial transient must be sufficiently long to ensure
convergence before accumulating Lyapunov exponent estimates or recording the
orthonormal bases used to analyze angles between CLV subspaces. This applies to
iterations performed both forward and backward along a reference trajectory. The
convergence rate depends on the differences between successive Lyapunov
exponents~\cite{ErshovPotapov98}.

In this paper, we consider high-dimensional chaotic systems with $\fulldim=200$
and a small positive largest Lyapunov exponent $\lambda_1$, typically of order
$0.1$ or less. For these systems, we observe that tangent-space iterations may
converge very slowly. Consequently, when the iterations are initialized with
independently chosen random perturbation vectors and the initial transient is
insufficiently long, repeated computations along the same reference trajectory
may yield noticeably different estimates of the Lyapunov exponents. Such
discrepancies indicate insufficient convergence of the tangent-space iterations
and may also affect the reliability of the computed angles between CLV
subspaces. This motivates the special initialization procedure described below.

One source of this problem is the orientation of the initial perturbation
vectors. Consider first their evolution without orthonormalization. Provided the
largest Lyapunov exponent is distinct, the direction of a generic perturbation
vector asymptotically aligns with the leading covariant Lyapunov
direction. However, convergence may be significantly delayed when the initial
vector has only a small component along that direction in the Oseledets
decomposition. In the limiting case, a vector belonging entirely to the
invariant subspace associated with the remaining Lyapunov exponents will not
converge to the dominant direction. Random initialization does not exclude such
unfavorable orientations. Moreover, QR orthonormalization preserves the
direction of the first perturbation vector, so it cannot correct its initially
poor alignment.

For subsequent vectors, the relevant objects are the subspaces spanned by the
first $k$ perturbation vectors. QR orthonormalization preserves these nested
subspaces, and their convergence to the corresponding backward Lyapunov
subspaces depends both on their initial orientation and on the differences
between successive Lyapunov exponents. An unfavorable initial orientation can
therefore considerably prolong the transient. In low-dimensional systems, this
difficulty can often be addressed simply by increasing the transient length. In
high-dimensional systems, however, the additional computational cost may become
prohibitively large.

To mitigate this effect, we propose a modified procedure for initializing the
perturbation vectors. Before starting the forward iterations used to compute the
Lyapunov exponents and $\bkwmat_k(t)$, we initialize a matrix of perturbation
vectors randomly, as usual. We then apply the following procedure.

First, the perturbation vectors are orthonormalized, and the reference system
and the variational equation are integrated from $t_0$ to $t_1$. The interval
$t_1-t_0$ is chosen to be equal to the orthonormalization interval used in the
subsequent computations. At $t_1$, the evolved perturbation vectors are sorted
in decreasing order of their lengths, and the number of swaps performed during
sorting is counted. The reference system is then reset to its initial state at
$t_0$, while the sorted perturbation vectors are retained without
modification. The procedure, consisting of orthonormalization, integration,
sorting, and resetting the reference system, is repeated until no swaps are
required, indicating that the ordering of the perturbation vectors has
stabilized. To prevent excessively long initialization, we impose a maximum
number of iterations. If this limit is reached before the ordering stabilizes,
the procedure is terminated, and the main computation begins with the
perturbation vectors obtained at that point.

As a result, we obtain an initial matrix of perturbation vectors whose columns
have been reordered according to their finite-time growth during the
initialization procedure. Our numerical tests indicate that this initialization
procedure substantially improves the convergence of tangent-space iterations and
reduces run-to-run variability in the computed Lyapunov exponents for
high-dimensional systems.

When analyzing angles between CLV subspaces, we apply the same initialization
procedure at the final point of the reference trajectory, using the adjoint
variational equation integrated backward in time, before starting the backward
iterations.

\section{\label{sec:two-point-math}Mathematical foundations of the two-point test}

Yang and Radons~\cite{GeomInertManif} proposed a Lyapunov projection method for
probing the geometry and estimating the dimension of inertial manifolds. The
method examines the errors of orthogonally projecting differences between nearby
trajectory states onto subspaces spanned by Lyapunov vectors at a reference
state. When the number of spanning vectors is smaller than the inertial manifold
dimension, the projection error generally contains a contribution linear in the
distance between states. Once the tangent space is fully spanned, the projection
error is expected to satisfy a quadratic upper bound, reflecting the local
curvature of the manifold. This transition was demonstrated numerically for the
Kuramoto-Sivashinsky equation, providing evidence that the physical Lyapunov
modes span the tangent space of the inertial manifold.

In this work, we propose a complementary two-point test for assessing whether
the local geometry of an attractor is consistent with the existence of a smooth
finite-dimensional inertial manifold.  The method uses backward Lyapunov vectors
at two nearby trajectory states to identify their assumed tangent spaces, while
forward Lyapunov vectors at the reference state are employed to construct an
oblique projection along the strongly decaying directions.  This projection
accounts for the splitting between physical and strongly decaying modes without
requiring the corresponding subspaces to be orthogonal. By combining the
displacement between the two states with the tangent-space information at both
states, we construct a correction that cancels the leading quadratic term in the
transverse displacement. For a $C^3$-smooth manifold, the resulting residual
satisfies an $O(\rho^3)$ bound, where $\rho$ measures the separation between the
states in the local coordinates. Observing an error consistent with this bound
provides additional numerical evidence supporting the inertial manifold
hypothesis.

Let $\vec x(t)\in\mathbb{R}^{\fulldim}$ be a trajectory of a dynamical system,
and choose a reference state $\vec x_0=\vec x(t_0)$. Let
$\bkwmat_\imdim(t_0)\in\mathbb{R}^{\fulldim\times\imdim}$ and
$\fwdmat_\imdim(t_0)\in\mathbb{R}^{\fulldim\times\imdim}$ denote the matrices
whose columns are the first $\imdim$ backward and forward orthonormal Lyapunov
vectors evaluated at $t_0$, respectively.  Consider another state
$\vec x_1=\vec x(t_1)$ on the same trajectory, close to $\vec x_0$ in phase
space, together with the corresponding Lyapunov matrices. Note that $t_0$ and
$t_1$ need not be close.  For brevity, throughout this section we omit the
dimension index $\imdim$ and the explicit time arguments, using the following
notation: $\vec x_j \equiv \vec x(t_j)$,
$\bkwandfwdmat_j \equiv \bkwandfwdmat_\imdim(t_j)$, $j=0,1$. For an arbitrary
point $\vec x$ in a neighborhood of $\vec x_0$, not necessarily belonging to the
trajectory, we define the displacement vector $\deltavecx=\vec x-\vec x_0$.  In
particular, for the nearby trajectory state $\vec x_1$, we write
$\deltavecx_1=\vec x_1-\vec x_0$.

We hypothesize that the attractor is contained in a smooth $\imdim$-dimensional
inertial manifold $\imanif$ and assume that the trajectory under consideration
lies on this manifold.  At $\vec x_0$, we assume that the tangent space
$\espace_0=T_{\vec x_0}\imanif$ is spanned by the columns of $\bkwmat_0$. We
also assume that the columns of $\fwdmat_0$ span the orthogonal complement of
the subspace $\fspace_0$ of rapidly decaying perturbations. Thus, we introduce
two subspaces:
\begin{equation}
  \label{eq:e-f-spaces}
  \espace_0 = \matimage\bkwmat_0,
  \qquad
  \fspace_0 = (\matimage\fwdmat_0)^\perp.
\end{equation}
Here $\matimage\mat{A}$ denotes the image (column space) of a matrix
$\mat{A}$. Assuming that $\espace_0$ and $\fspace_0$ are transverse (see
discussion below), we obtain the direct-sum decomposition
\begin{equation}
  \label{eq:bkw-oplus-fwd}
  \mathbb{R}^{\fulldim} = \espace_0 \oplus \fspace_0.
\end{equation}

Consider the matrix
\begin{equation}
  \label{eq:p-matrix}
  \mat P_0=(\fwdmat_0)^\transp \bkwmat_0.
\end{equation}
As discussed above (see Eq.~\eqref{eq:matrix-p-for-angles}), the arcsine of the
smallest singular value of $\mat P_0$ gives the minimum angle between the
subspaces $\espace_0$ and $\fspace_0$. Under the hyperbolic separation
hypothesis discussed above, this angle is expected to be bounded away from zero
when $\imdim$ is the dimension of the inertial manifold. This implies that the
subspaces $\espace_0$ and $\fspace_0$ are uniformly transverse. For other
choices of the splitting dimension, the angle may approach zero, making
$\mat P_0$ nearly singular.  In this case, the direct-sum decomposition
\eqref{eq:bkw-oplus-fwd} may still hold, but the decomposition of vectors into
components belonging to $\espace_0$ and $\fspace_0$ becomes numerically
ill-conditioned.  To avoid numerical instability in the two-point test, we
exclude reference states $\vec x_0$ for which the smallest singular value of
$\mat P_0$ falls below a prescribed small positive threshold. Thus, in the
following derivation, we assume that $\mat P_0$ is nonsingular and sufficiently
far from singularity at all reference states retained for the two-point test.

For the subsequent analysis, we introduce a new basis $\dualfwdmat_0$ in the
subspace $\matimage\fwdmat_0$, biorthogonal to the columns of $\bkwmat_0$, i.e.,
\begin{equation}
  \label{eq:dual-basis-def}
  (\dualfwdmat_0)^\transp \bkwmat_0 = \idntmat_\imdim,
\end{equation}
where $\idntmat_\imdim$ is the identity matrix of size $\imdim$. The new basis
can be obtained by multiplying $\fwdmat_0$ by a nonsingular matrix. To find this
transformation matrix, we rewrite Eq.~\eqref{eq:p-matrix} as
\begin{equation}
  \mat P_0^{-1}(\fwdmat_0)^\transp \bkwmat_0
  = \idntmat_\imdim.
\end{equation}
Comparing this expression with Eq.~\eqref{eq:dual-basis-def}, we obtain
\begin{equation}
  \label{eq:dual-basis}
  \dualfwdmat_0 = \fwdmat_0(\mat P_0^{-1})^\transp.
\end{equation}
Since $\mat P_0$ is nonsingular, the transformation between $\fwdmat_0$ and
$\dualfwdmat_0$ is invertible.  Therefore, these matrices span the same
subspace:
\begin{equation}
  \matimage\dualfwdmat_0 = \matimage\fwdmat_0.
\end{equation}
Consequently, their orthogonal complements also coincide,
and the subspace $\fspace_0$ can equivalently be written as
\begin{equation}
  \fspace_0 = (\matimage\dualfwdmat_0)^\perp.
\end{equation}

By the direct-sum decomposition \eqref{eq:bkw-oplus-fwd}, any displacement
vector $\deltavecx$ from $\vec x_0$ can be uniquely represented as
\begin{equation}
  \label{eq:delta-x-decomp}
  \deltavecx = \longitcomp + \transvcomp,
\end{equation}
where $\longitcomp\in\espace_0$ and $\transvcomp\in\fspace_0$ are the
longitudinal and transverse components, respectively. Since the columns of
$\bkwmat_0$ form an orthonormal basis of $\espace_0$, the longitudinal component
can be expressed as
\begin{equation}
  \label{eq:longit-dev}
  \longitcomp = \bkwmat_0 \longitdev,
\end{equation}
where $\longitdev\in\mathbb{R}^\imdim$ is the coordinate vector of $\longitcomp$
in this basis. As shown above, the matrices $\dualfwdmat_0$ and $\fwdmat_0$ span
the same subspace. Since $\fspace_0$ is the orthogonal complement of this
subspace, $\transvcomp\in\fspace_0$ means that $\transvcomp$ is orthogonal to
every column of $\dualfwdmat_0$.  Multiplication by $(\dualfwdmat_0)^\transp$
computes the scalar products with these columns. Therefore, the orthogonality
condition is equivalent to
\begin{equation}
  \label{eq:fwdmat-kernel}
  (\dualfwdmat_0)^\transp \transvcomp = 0.
\end{equation}
The set of all vectors satisfying this equation is called the kernel of
$(\dualfwdmat_0)^\transp$.  Thus,
$\transvcomp \in \matkernel((\dualfwdmat_0)^\transp)$.

Substituting the coordinate representation of $\longitcomp$ from
Eq.~\eqref{eq:longit-dev} into Eq.~\eqref{eq:delta-x-decomp} and multiplying
both sides by $(\dualfwdmat_0)^\transp$, we obtain, using
Eqs.~\eqref{eq:dual-basis-def} and~\eqref{eq:fwdmat-kernel}, the coordinates of
the longitudinal component:
\begin{equation}
  \label{eq:get-longit-dev}
  (\dualfwdmat_0)^\transp \deltavecx = \longitdev.
\end{equation}
Multiplying this equation by $\bkwmat_0$ and using Eq.~\eqref{eq:longit-dev}, we
obtain
\begin{equation}
  \label{eq:get-longit-comp}
  \projlongit \deltavecx = \longitcomp,
\end{equation}
where
\begin{equation}
  \label{eq:longit-projection}
  \projlongit = \bkwmat_0 (\dualfwdmat_0)^\transp
\end{equation}
is the longitudinal projection operator. It projects the displacement vector
$\deltavecx$ onto $\espace_0$ along $\fspace_0$. Since these subspaces are not
necessarily orthogonal, the projection is generally oblique. The corresponding
transverse projection operator, which projects onto $\fspace_0$ along
$\espace_0$, is defined as
\begin{equation}
  \label{eq:transv-projection}
  \projtransv = \idntmat_\fulldim - \projlongit.
\end{equation}
It extracts the transverse component of the displacement:
\begin{equation}
  \label{eq:get-transv-comp}
  \projtransv \deltavecx = \transvcomp.
\end{equation}

Recall that a projection operator $\projgeneric$ on a vector space $V$ is a
linear operator $\projgeneric\colon V\to V$ satisfying
$\projgeneric^2=\projgeneric$. In other words, once a vector has been projected,
applying the same projection again leaves it unchanged. Let us verify this
property for the operators introduced above.  Using Eqs.~\eqref{eq:longit-dev}
and~\eqref{eq:dual-basis-def}, we obtain
\begin{equation}
  \projlongit\longitcomp
  =\bkwmat_0(\dualfwdmat_0)^\transp\bkwmat_0\longitdev
  =\bkwmat_0\longitdev
  =\longitcomp.
\end{equation}
On the other hand, Eq.~\eqref{eq:fwdmat-kernel} gives
\begin{equation}
  \projlongit\transvcomp
  =\bkwmat_0(\dualfwdmat_0)^\transp\transvcomp
  =0.
\end{equation}
Thus, $\projlongit$ preserves the longitudinal component and eliminates the
transverse one. Since $\projtransv=\idntmat_\fulldim-\projlongit$, the opposite
holds for the transverse projection:
\begin{equation}
  \projtransv\longitcomp=0,
  \qquad
  \projtransv\transvcomp=\transvcomp.
\end{equation}
Therefore, for an arbitrary displacement vector $\deltavecx$, we have
\begin{equation}
  \begin{aligned}
    \projlongit^2\deltavecx
    &=\projlongit\longitcomp
      =\longitcomp
      =\projlongit\deltavecx,\\
    \projtransv^2\deltavecx
    &=\projtransv\transvcomp
      =\transvcomp
      =\projtransv\deltavecx.
  \end{aligned}
\end{equation}
This confirms that both operators are projections.

In summary, any point $\vec x$ near $\vec x_0$ can be uniquely represented as
\begin{equation}
  \label{eq:arbitrary-point-via-uv}
  \vec x = \vec x_0 + \bkwmat_0 \longitdev + \transvcomp,
\end{equation}
where $\longitdev$ gives the coordinates of the longitudinal displacement along
the tangent plane $\vec x_0+\espace_0$, while $\transvcomp\in\fspace_0$
describes the deviation from this plane along the transverse subspace
$\fspace_0$.

Under the hypothesis introduced above, the trajectory lies on a smooth
$\imdim$-dimensional inertial manifold $\imanif$.  Since
$\espace_0=T_{\vec x_0}\imanif$, the longitudinal coordinates $\longitdev$ can
also be used as local coordinates on the manifold itself. Indeed, the mapping
(see Eq.~\eqref{eq:get-longit-dev})
\begin{equation}
  \longitdev =
  (\dualfwdmat_0)^\transp(\vec x-\vec x_0)
\end{equation}
assigns to each point $\vec x$ its longitudinal coordinates.  When restricted to
$\imanif$, its derivative at $\vec x_0$ is invertible, since
$(\dualfwdmat_0)^\transp\bkwmat_0=\idntmat_\imdim$.  By the inverse function
theorem, this mapping is locally one-to-one on $\imanif$. Thus, the same vector
$\longitdev$ represents both the coordinates of the longitudinal displacement in
$\espace_0$ and the local coordinates of the corresponding point on
$\imanif$. Consequently, the transverse component can be expressed as a smooth
function
\begin{equation}
  \label{eq:imfunc-def}
  \transvcomp=\imfunc(\longitdev),
  \qquad
  \imfunc:U\subset\mathbb{R}^\imdim\to\fspace_0,
\end{equation}
where $U$ is a neighborhood of the origin. An arbitrary trajectory point
$\vec x_1$ sufficiently close to $\vec x_0$ can therefore be parameterized as
\begin{equation}
  \label{eq:trajectory-point-via-u}
  \vec x_1 = \vec x_0 + \bkwmat_0 \longitdev
  + \imfunc(\longitdev).
\end{equation}
Since the manifold passes through $\vec x_0$ and $\espace_0$ is its tangent
space at this point,
\begin{equation}
  \label{eq:imfun-prop}
  \imfunc(0)=0,
  \qquad
  \diffoperat\imfunc(0)=0,
\end{equation}
where $\diffoperat\imfunc(0)$ is the Jacobian matrix
of $\imfunc$ at the origin.

In principle, one could attempt to reconstruct the functions
$\imfunc(\longitdev)$ by approximating clouds of attractor points near many
reference states $\vec x_0$. The resulting local approximations could then be
combined to construct an approximation of the inertial manifold $\imanif$.
However, this approach is computationally expensive.  Due to the curse of
dimensionality, obtaining sufficiently dense clouds of points in a
high-dimensional space requires collecting a very large amount of data.

In this work, we propose a simpler and computationally less expensive approach
based on a two-point test.  Instead of reconstructing the functions
$\imfunc(\longitdev)$, we examine the consistency of their local geometry using
only two nearby trajectory states: a reference state $\vec x_0$ and another
state $\vec x_1$. Using the Lyapunov vectors at these states, we obtain a
second-order approximation of $\imfunc(\longitdev_1)$ without explicitly
reconstructing the function itself.

For a sufficiently smooth inertial manifold, the error of this approximation is
expected to be $O(\rho^3)$, where $\rho$ measures the separation between the two
states and will be defined precisely below. Observing an error consistent with
this cubic upper bound provides additional numerical evidence supporting the
hypothesis that the attractor lies on a smooth inertial manifold.

To carry out the proposed procedure, we first need to determine the Jacobian
matrix $\diffoperat\imfunc(\longitdev_1)$ at the manifold point $\vec
x_1$. Consider an infinitesimal displacement $d\vec x$ tangent to $\imanif$ at
$\vec x_1$.  Since the longitudinal and transverse components are defined by
linear operators fixed at $\vec x_0$, their differentials satisfy
\begin{equation}
  \label{eq:du-dv-vs-dx}
  d\longitdev = (\dualfwdmat_0)^\transp d\vec x,
  \qquad
  d\transvcomp = \projtransv d\vec x.
\end{equation}

For an arbitrary displacement $d\vec x$ in the phase space, these equations do
not allow us to express $d\transvcomp$ in terms of $d\longitdev$, since the
longitudinal and transverse components are independent.  However, in our case
$d\vec x$ belongs to the tangent space $\espace_1$ of the inertial manifold at
$\vec x_1$.  By our hypothesis, this space is spanned by the columns of
$\bkwmat_1$. Therefore, we can write
\begin{equation}
  \label{eq:dx-vs-da}
  d\vec x = \bkwmat_1 d\vec a,
\end{equation}
where $d\vec a\in\mathbb{R}^\imdim$ contains the coordinates of the tangent
displacement in this basis.

Substituting Eq.~\eqref{eq:dx-vs-da} into Eq.~\eqref{eq:du-dv-vs-dx}, we obtain
\begin{equation}
  \label{eq:du-dv-vs-da}
  d\longitdev = \mat A_1 d\vec a,
  \qquad
  d\transvcomp = \projtransv \bkwmat_1 d\vec a,
\end{equation}
where
\begin{equation}
  \label{eq:a-matrix}
  \mat A_1 = (\dualfwdmat_0)^\transp \bkwmat_1.
\end{equation}

The matrix $\mat A_1$ is nonsingular within the neighborhood where the local
parameterization \eqref{eq:trajectory-point-via-u} is valid. Indeed, this
condition means that the tangent space $\espace_1$ remains transverse to
$\fspace_0$. In numerical computations, points where $\mat A_1$ becomes poorly
conditioned are excluded from the analysis.

We can therefore eliminate $d\vec a$ from Eq.~\eqref{eq:du-dv-vs-da} and obtain
\begin{equation}
  \label{eq:dv-vs-du}
  d\transvcomp = \mat G_1 d\longitdev,
\end{equation}
where
\begin{equation}
  \label{eq:g-matrix}
  \mat G_1 = \projtransv \bkwmat_1 \mat A_1^{-1}.
\end{equation}
Since $\transvcomp=\imfunc(\longitdev)$ on the manifold, the matrix $\mat G_1$
is precisely its Jacobian at $\longitdev_1$:
\begin{equation}
  \label{eq:deriv_h}
  \mat G_1 = \diffoperat\imfunc(\longitdev_1).
\end{equation}

We now construct an approximation of the function $\imfunc(\longitdev)$ at
$\longitdev=\longitdev_1$.  For sufficiently small $\longitdev_1$, consider the
function $\imfunc$ along the line segment $s\longitdev_1$, where
$0\leq s\leq 1$. By the chain rule and using $\imfunc(0)=0$, we obtain
\begin{equation}
  \frac{d}{ds}\imfunc(s\longitdev_1)
  =\diffoperat\imfunc(s\longitdev_1)\longitdev_1,
  \qquad
  \imfunc(\longitdev_1)
  =\int_0^1
  \diffoperat\imfunc(s\longitdev_1)\longitdev_1\,ds.
\end{equation}
This integral can be approximated using the trapezoidal rule. Taking into
account Eqs.~\eqref{eq:imfun-prop} and~\eqref{eq:deriv_h}, we obtain
\begin{equation}
  \imfunc(\longitdev_1) \approx
  \frac{1}{2}\left(
    \diffoperat\imfunc(0)
    +\diffoperat\imfunc(\longitdev_1)
  \right)\longitdev_1
  =\frac{1}{2}\mat G_1\longitdev_1.
\end{equation}

The corresponding approximation error is
\begin{equation}
  \label{eq:e-expression}
  \residual
  =\imfunc(\longitdev_1)
  -\frac{1}{2}\diffoperat\imfunc(\longitdev_1)\longitdev_1
  =\transvcomp_1-\frac{1}{2}\mat G_1\longitdev_1.
\end{equation}
Assume that $\imfunc$ is at least $C^3$ in a neighborhood of the origin. For the
integrand $g(s)=\diffoperat\imfunc(s\longitdev_1)\longitdev_1$, its second
derivative with respect to $s$ is
\begin{equation}
  g''(s)=D^3\imfunc(s\longitdev_1)
  [\longitdev_1,\longitdev_1,\longitdev_1].
\end{equation}
Since the third derivative of $\imfunc$ is bounded in a sufficiently small
neighborhood of the origin, $g''(s)$ is of order $O(\|\longitdev_1\|^3)$.  The
standard trapezoidal-rule error bound~\cite{SuliMayers2003} therefore gives the
estimate that we will test numerically:
\begin{equation}
  \label{eq:e-cubic-estimate}
  \|\residual\|=
  O\left(\|\longitdev_1\|^3\right)
  \quad\text{as}\quad
  \longitdev_1\to 0.
\end{equation}

An estimate can also be obtained for the transverse displacement
$\transvcomp_1$. Since $\imfunc(0)=0$ and $\diffoperat\imfunc(0)=0$, the Taylor
expansion of $\imfunc$ has no constant or linear terms. For a $C^2$ function,
the first possible nonzero term is quadratic.  Therefore,
\begin{equation}
  \label{eq:v-quadratic-estimate}
  \|\transvcomp_1\|=
  O\left(\|\longitdev_1\|^2\right)
  \quad\text{as}\quad
  \longitdev_1\to 0.
\end{equation}
In this work, however, we numerically examine only the scaling of the residual
$\residual$ predicted by Eq.~\eqref{eq:e-cubic-estimate}.

\section{\label{sec:two-point-numeric}Numerical implementation of the two-point
  test}

Direct evaluation of the residual $\residual$ from Eq.~\eqref{eq:e-expression}
involves several matrix operations that can be computationally expensive and may
amplify roundoff errors. We therefore seek a more efficient formulation that
avoids unnecessary matrix operations.

First, using Eq.~\eqref{eq:g-matrix} and the definitions of the projection
operators \eqref{eq:transv-projection} and~\eqref{eq:longit-projection}, we can
rewrite $\mat G_1$ as
\begin{equation}
  \label{eq:g-simplified}
  \begin{aligned}
    \mat G_1
    &= \projtransv \bkwmat_1 \mat A_1^{-1} \\
    &= \left(
      \idntmat_\fulldim -
      \bkwmat_0 (\dualfwdmat_0)^\transp
      \right)
      \bkwmat_1 \mat A_1^{-1} \\
    &= \bkwmat_1 \mat A_1^{-1} -
       \bkwmat_0
       \left(
         (\dualfwdmat_0)^\transp \bkwmat_1
       \right)
       \mat A_1^{-1} \\
    &= \bkwmat_1 \mat A_1^{-1} - \bkwmat_0.
  \end{aligned}
\end{equation}
In the last step, we used the definition of $\mat A_1$ from
Eq.~\eqref{eq:a-matrix}.

We now consider the computation of $\longitdev_1$.  According to
Eq.~\eqref{eq:get-longit-dev}, this requires the dual basis
$\dualfwdmat_0$. However, explicitly constructing this basis introduces
unnecessary matrix operations. We can avoid them by substituting
Eq.~\eqref{eq:dual-basis} into Eq.~\eqref{eq:get-longit-dev}, which gives
\begin{equation}
  \mat P_0^{-1}(\fwdmat_0)^\transp
  \deltavecx_1 = \longitdev_1.
\end{equation}
Explicit matrix inversion is generally less efficient and may introduce
additional roundoff errors.  It is therefore preferable to solve the
corresponding linear system directly. To this end, we first compute
\begin{equation}
  \label{eq:b-expression}
  \vec b_1 = (\fwdmat_0)^\transp \deltavecx_1
\end{equation}
and then obtain $\longitdev_1$ by solving
\begin{equation}
  \label{eq:compute-u}
  \mat P_0 \longitdev_1 = \vec b_1.
\end{equation}

Next, we evaluate the product $\mat G_1\longitdev_1$, which appears in the
expression for the residual \eqref{eq:e-expression}. Using
Eq.~\eqref{eq:g-simplified}, we obtain
\begin{equation}
  \mat G_1\longitdev_1
  = \bkwmat_1\mat A_1^{-1}\longitdev_1
  - \bkwmat_0\longitdev_1.
\end{equation}
To compute the first term without explicitly inverting $\mat A_1$, we introduce
an auxiliary vector $\vec c_1\in\mathbb{R}^\imdim$ defined by
\begin{equation}
  \label{eq:c-expression}
  \mat A_1\vec c_1=\longitdev_1.
\end{equation}
Multiplying this equation by $\mat P_0$ and using Eqs.~\eqref{eq:a-matrix}
and~\eqref{eq:dual-basis}, we obtain
\begin{equation}
  (\fwdmat_0)^\transp\bkwmat_1\vec c_1
  = \mat P_0\longitdev_1.
\end{equation}
According to Eq.~\eqref{eq:compute-u}, the right-hand side equals $\vec
b_1$. Therefore, $\vec c_1$ can be found by solving the linear system
\begin{equation}
  \label{eq:compute-c}
  \mat H_1\vec c_1=\vec b_1,
\end{equation}
where
\begin{equation}
  \label{eq:h-matrix}
  \mat H_1=(\fwdmat_0)^\transp\bkwmat_1.
\end{equation}
Since $\mat H_1=\mat P_0\mat A_1$, its nonsingularity follows from the
previously assumed nonsingularity of $\mat P_0$ and $\mat A_1$. Finally, using
the computed vector $\vec c_1$, we obtain
\begin{equation}
  \mat G_1\longitdev_1
  = \bkwmat_1\vec c_1-\bkwmat_0\longitdev_1.
\end{equation}

The transverse displacement vector $\transvcomp_1$ can be obtained from
Eq.~\eqref{eq:arbitrary-point-via-uv} as
\begin{equation}
  \label{eq:compute-v}
  \transvcomp_1 = \deltavecx_1 - \bkwmat_0 \longitdev_1.
\end{equation}
Substituting this expression and the previously obtained expression for
$\mat G_1\longitdev_1$ into Eq.~\eqref{eq:e-expression}, we arrive at the final
formula for computing the residual:
\begin{equation}
  \label{eq:compute-e}
  \residual = \deltavecx_1 - \frac{1}{2}
  \left(
    \bkwmat_0 \longitdev_1 +
    \bkwmat_1 \vec c_1
  \right).
\end{equation}

In summary, given a reference trajectory state $\vec x_0$ and a nearby state
$\vec x_1$, together with the corresponding Lyapunov matrices $\bkwmat_0$,
$\bkwmat_1$, and $\fwdmat_0$, we first compute the displacement vector
$\deltavecx_1=\vec x_1-\vec x_0$, the matrices $\mat P_0$ and $\mat H_1$ from
Eqs.~\eqref{eq:p-matrix} and~\eqref{eq:h-matrix}, and the vector $\vec b_1$ from
Eq.~\eqref{eq:b-expression}.  Next, we solve the linear systems
\eqref{eq:compute-u} and~\eqref{eq:compute-c} to obtain $\longitdev_1$ and
$\vec c_1$, respectively.  Finally, we compute the residual $\residual$ using
Eq.~\eqref{eq:compute-e}.

We will test the predicted scaling of the residual as the two states approach
each other. For this purpose, we introduce
\begin{equation}
  \label{eq:compute-rho-de}
  \rho=\|\longitdev_1\|,
  \qquad
  d_e=\|\residual\|.
\end{equation}
Under the geometric hypotheses introduced above, if the inertial manifold
$\imanif$ is $C^3$-smooth in a neighborhood of the reference state $\vec x_0$,
the following asymptotic estimates holds:
\begin{equation}
  \label{eq:goal-scaling}
  d_e=O(\rho^3),
  \qquad \rho\to 0.
\end{equation}

The numerical test is performed as follows. First, we choose the maximum
dimension $m_{\text{max}}$ to be examined.  To this end, we perform the angle
test described above and select $m_{\text{max}}$ somewhat larger than the
dimension estimated from this test. Next, we sample the system trajectory at
regular time intervals and store the trajectory states $\vec x$ together with
the corresponding matrices $\bkwmat$ and $\fwdmat$.  These matrices are computed
with $m_{\text{max}}$ columns, allowing us to perform the two-point test for any
dimension $1\leq m\leq m_{\text{max}}$.

We then examine all pairs of the collected states. For each pair
$(\vec x_i,\vec x_j)$ whose Euclidean distance in phase space,
\begin{equation}
  r=\|\vec x_j-\vec x_i\|,
\end{equation}
satisfies $r<r_{\text{max}}$, we compute $\rho$ and $d_e$ for different values
of $m$. Each pair is processed in both directions: first, one state is used as
the reference state and the other as the nearby state, and then their roles are
reversed. Since the projections are defined relative to the reference state, the
two calculations generally give different results. The computed values are
stored in a file for subsequent analysis.

The maximum distance $r_{\text{max}}$ at which two states can be considered
sufficiently close is not known in advance.  Moreover, for high-dimensional
systems, obtaining enough close recurrences to investigate the asymptotic
behavior as $\rho\to 0$ may require very long trajectories and considerable
computational resources. However, the distribution of $\rho$ provides a
practical criterion for selecting a suitable range of distances.

Recall that the distribution of distances between attractor states is closely
related to the correlation dimension $D_2$ of the
attractor~\cite{KantzSchreiber2004}. In a scaling region, the correlation sum
follows a power law $C(r)\sim r^{D_2}$, and the corresponding probability
density is expected to scale as $r^{D_2-1}$. Since $\rho$ measures the
longitudinal separation between nearby states, we expect a similar power-law
region in its distribution at sufficiently small distances, provided that the
projection does not significantly distort these distances.

Thus, we choose $r_{\text{max}}$ based on preliminary numerical experiments,
seeking a balance between the range of distances covered, the amount of
collected data, and the computational cost.  For this choice of
$r_{\text{max}}$, we compute the values of $\rho$ and examine their distribution
for each trial dimension $m$.  We then select the range of small $\rho$ where
the distribution exhibits power-law behavior and use the corresponding data for
the subsequent analysis of the scaling of $d_e$.  The chosen value of
$r_{\text{max}}$ is considered appropriate if a large fraction of the collected
data falls within this power-law region and the retained data are sufficient for
a reliable estimation of the scaling exponent.

After computing $\rho$ and $d_e$ for different trial dimensions $m$, we need to
test the scaling predicted by Eq.~\eqref{eq:goal-scaling}. A straightforward
power-law fit is not sufficient for this purpose, since the estimate provides an
upper bound rather than an exact scaling law. Indeed, the leading cubic term
may vanish, resulting in faster decay of the residual.

We use the following procedure. First, for each trial dimension $m$, we
determine the range $[\rho_{\text{min}},\rho_{\text{max}}]$ covered by the
computed data. We divide this range into $N_{\text{bins}}$ intervals of equal
width. In our computations, we found $N_{\text{bins}}=50$ to be a suitable
choice. We group the values of $d_e$ according to the interval containing the
corresponding $\rho$. This procedure is similar to histogram construction, but
instead of counting the observations, we store their values in arrays associated
with the intervals. To avoid estimates based on very small samples, intervals
containing fewer than $50$ observations are excluded from further analysis. For
each interval, we estimate the upper part of the distribution using a high
percentile $p$ rather than the maximum value. This reduces the influence of
occasional numerical outliers. We use the 95th percentile, corresponding to
$p=0.95$.

For completeness, recall that in the nearest-rank method, the percentile of an
array containing $N$ elements is computed by first sorting the elements in
ascending order and then selecting the element at position
$k=\lceil Np\rceil$, where the positions are numbered starting from
one.

The percentile values computed directly from $d_e$ may be systematically biased
by variations of $\rho$ within each interval. For example, if $d_e=a\rho^\gamma$
with $a>0$ and $\gamma>0$, higher values of $d_e$ correspond to larger values of
$\rho$. Consequently, a high percentile of $d_e$ generally corresponds to a
value of $\rho$ larger than the interval center.

To reduce this bias, we actually store the normalized values $q=d_e/\rho^3$ in
the arrays associated with the intervals. We then compute the percentile
$\widehat q_j$ for each interval, where $j$ denotes the number of the interval,
and recover the corresponding estimate of the residual norm at the interval
center $\rho_j$ as
\begin{equation}
  \widehat d_{e,j}=\widehat q_j\rho_j^3.
\end{equation}
For an exact cubic dependence $d_e=a\rho^3$, the normalized quantity $q=a$ is
constant, so this procedure eliminates the bias caused by variations of $\rho$
within an interval.  For other power laws, some bias may remain.

Finally, we approximate the dependence of $\widehat d_{e,j}$ on $\rho_j$ by a
power law
\begin{equation}
  \widehat d_{e,j}\approx a\rho_j^\gamma,
\end{equation}
where the parameters $a$ and $\gamma$ are determined by least squares. A
logarithmic linear fit is used first to obtain their initial estimates and then
these values are fine tuned by nonlinear least squares in the original
coordinates.

Thus, for each trial dimension $m$, we determine the exponent $\gamma$ and plot
$k=\gamma-3$ as a function of $m$.  According to Eq.~\eqref{eq:goal-scaling}, an
asymptotic power law is consistent with the predicted cubic upper bound if
$k\geq0$.  We take the smallest trial dimension $m$ for which $k$ becomes
nonnegative within numerical uncertainty as a candidate estimate of the inertial
manifold dimension.

In this work, we implement a simple version of the proposed two-point test by
combining all pairs $(\rho,d_e)$ obtained from the considered trajectory states
into a single data set for each trial dimension $m$. Thus, the fitted exponent
characterizes the statistical behavior of the pooled data rather than the local
geometry near a particular reference state. Values of $k$ close to zero or
positive are consistent with cubic or faster decay of the residual and provide
numerical evidence supporting the hypothesis of a $C^3$-smooth inertial
manifold. A negative value of $k$ indicates slower decay than predicted by
Eq.~\eqref{eq:goal-scaling}. However, this does not necessarily imply the
absence of an inertial manifold, since the result may be affected by
finite-distance effects, numerical errors, or insufficient smoothness of the
manifold.

Although the proposed two-point test alone cannot rigorously establish the
existence of an inertial manifold or uniquely determine its dimension, it
provides information complementary to the angle test discussed above. The angle
test examines the separation between the physical and strongly decaying Lyapunov
modes, whereas the two-point test examines the consistency of finite
displacements between trajectory states with the local geometry of a smooth
manifold. Agreement between the dimension estimates obtained by these two
methods therefore provides stronger numerical evidence for the existence of an
inertial manifold of the estimated dimension than either test alone.


\section{\label{sec:two-point-apps}Inertial manifolds in chaotic
  reaction--diffusion chains: Two-point test and angle method}

We now apply the proposed two-point test together with the angle test to chaotic
reaction--diffusion chains with two-dimensional local dynamics. We consider
chains consisting of $N=100$ elements:
\begin{equation}
  \label{eq:generic-form}
  \begin{aligned}
    \dot x_n &= f(x_n, y_n) + \varepsilon
    (s_{xx} D(x_n) + s_{xy} D(y_n)),\\
    \dot y_n &= g(x_n, y_n) + \varepsilon
    (s_{yx} D(x_n) + s_{yy} D(y_n)),
  \end{aligned}
\end{equation}
where $n=1,\ldots,N$, and $D$ is the discrete Laplacian:
\begin{equation}
  D(\xi_n) = \xi_{n-1} - 2 \xi_n + \xi_{n+1}.
\end{equation}
The resulting phase space has dimension $\fulldim=2N=200$.

The matrix
\begin{equation}
  \label{eq:s-matrix}
  \mat S =
  \begin{pmatrix}
    s_{xx} & s_{xy} \\
    s_{yx} & s_{yy}
  \end{pmatrix}
\end{equation}
specifies the coupling structure, while $\varepsilon$ controls the overall
coupling strength.

We impose homogeneous Dirichlet boundary conditions:
\begin{equation}
  \label{eq:chain-bc}
  x_0=y_0=0, \qquad
  x_{N+1}=y_{N+1}=0.
\end{equation}
These boundary conditions make the boundary elements dynamically different from
the interior ones. As a result, the manifold of fully synchronized states,
$x_n=X$, $y_n=Y$, is no longer invariant for nonzero coupling. This choice of
boundary conditions allows us to avoid a trivial mechanism of dimensionality
reduction associated with full synchronization and focus on nontrivial inertial
manifolds.

All chains considered below are numerically integrated using the classical
fourth-order Runge-Kutta method with a fixed time step $\Delta t=10^{-3}$.

\subsection{Stuart-Landau chain with real diffusion}

We first consider a chain of Stuart-Landau oscillators with real diffusive
coupling. This system is a spatially discrete version of the complex
Ginzburg--Landau equation with a real diffusion coefficient, which is known to
exhibit spatiotemporal chaos~\cite{SherrattSmith2012}. The local dynamics is
governed by the complex equation
\begin{equation}
  \label{eq:landstu-local-complex}
  \dot a_n=a_n-(b_3+\ramuno c_3)|a_n|^2a_n.
\end{equation}
Substituting $a_n=x_n+\ramuno y_n$ into this equation, we obtain
\begin{equation}
  \label{eq:landstu-local}
  \begin{aligned}
    \dot x_n &= x_n - (b_3 x_n-c_3 y_n)(x_n^2 + y_n^2),\\
    \dot y_n &= y_n - (c_3 x_n+b_3 y_n)(x_n^2 + y_n^2).
  \end{aligned}
\end{equation}
Thus, we consider the chain~\eqref{eq:generic-form} with local dynamics given by
Eq.~\eqref{eq:landstu-local} and the coupling matrix
\begin{equation}
  \label{eq:s-matrix-landstu}
  \mat S =
  \begin{pmatrix}
    1 & 0 \\
    0 & 1
  \end{pmatrix}.
\end{equation}
We set $b_3=1$, $c_3=2$, and $\varepsilon=20$.  The initial conditions are
generated as described in Sec.~\ref{sec:chain-init-cond} with $s_0=4$.

\begin{figure}
  \centering
  \includegraphics{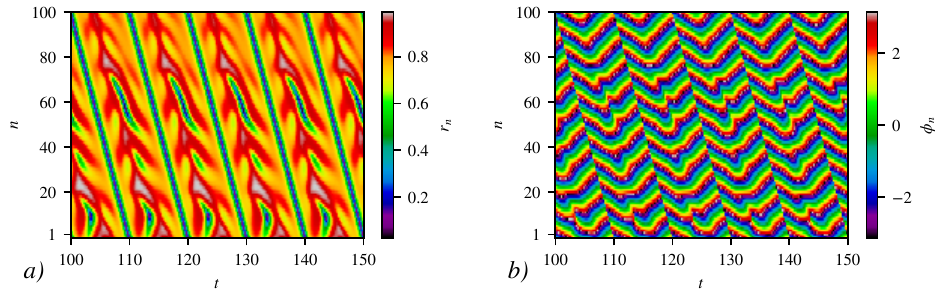}
  \caption{\label{fig:landstu-sptm}Spatiotemporal diagrams for the Stuart-Landau
    chain: (a) amplitude $r_n=\sqrt{x_n^2+y_n^2}$; (b) phase
    $\phi_n=\operatorname{atan2}(y_n,x_n)$.}
\end{figure}

The individual oscillators exhibit stable limit-cycle dynamics, whereas chaotic
dynamics in the chain emerges through their interaction. The spatiotemporal
diagrams in Fig.~\ref{fig:landstu-sptm} illustrate the dynamics of the chain.
Panel (a) shows the amplitude $r_n=\sqrt{x_n^2+y_n^2}$, while panel (b) shows
the phase $\phi_n=\operatorname{atan2}(y_n,x_n)$.  Both diagrams reveal
pronounced wave-like structures with irregular variations in space and time.

\begin{figure}
  \centering
  \includegraphics{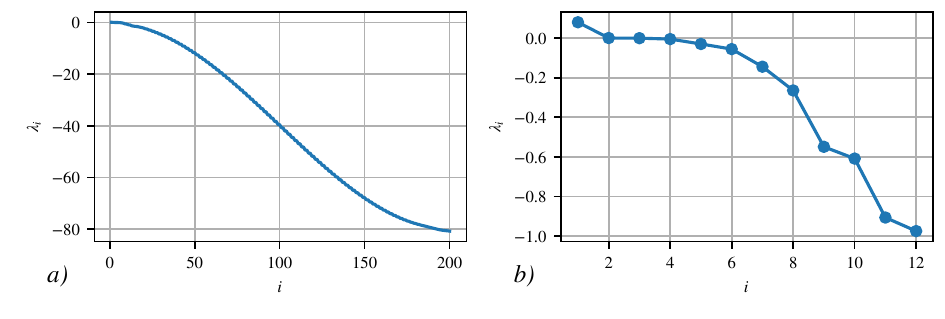}
  \caption{\label{fig:landstu-lyap}Lyapunov spectrum of the Stuart-Landau chain:
    (a) all 200 exponents; (b) the 12 largest exponents.  The Kaplan--Yorke
    dimension is $D_{\text{KY}}=5.824$.}
\end{figure}

The chaotic nature of the dynamics is confirmed by the Lyapunov spectrum shown
in Fig.~\ref{fig:landstu-lyap}. Panel (a) shows the full spectrum, while panel
(b) shows the 12 largest exponents.  The largest Lyapunov exponent is positive
but relatively small compared with the magnitudes of the strongly negative
exponents.  The second and third exponents are close to zero, as expected from
the autonomous nature of the system and its global phase symmetry. The
Kaplan--Yorke dimension of the chaotic attractor is $D_{\text{KY}}=5.824$.

The existence of inertial manifolds has been established for the one-dimensional
complex Ginzburg--Landau equation~\cite{Temam1997} and its finite-difference
approximations~\cite{Lord1997}. Since the Stuart-Landau chain considered here is
a spatially discrete counterpart of this equation, we expect that an inertial
manifold may also exist in the chain.

\begin{figure}
  \centering
  \includegraphics{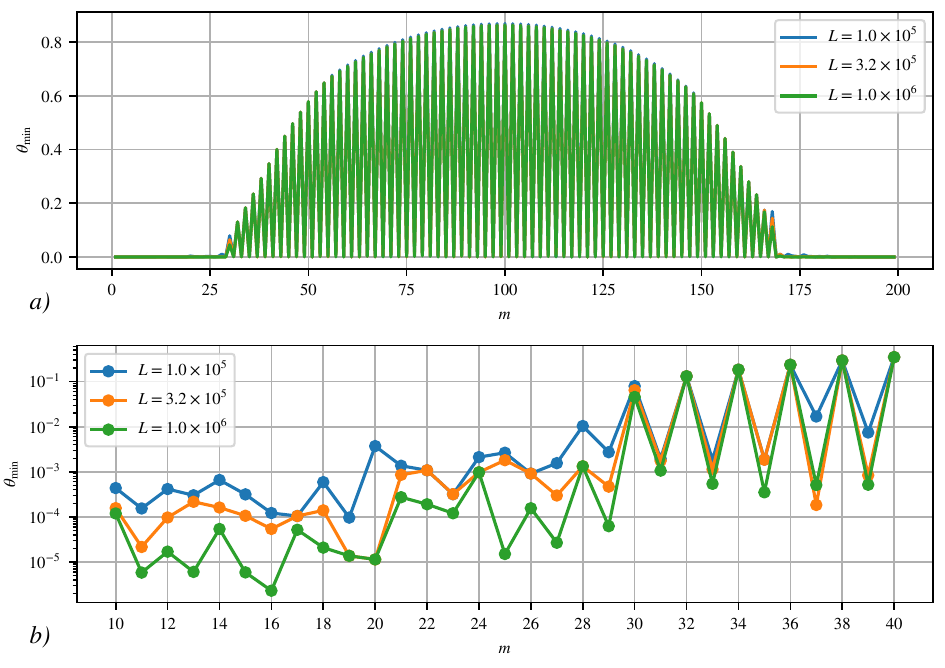}
  \caption{\label{fig:landstu-minang}Minimum angles between tangent subspaces as
    functions of the splitting dimension $m$ for the Stuart-Landau chain. The
    curves correspond to three different trajectory lengths: $L$ on the legends
    denotes the number of tested trajectory points that are sampled with the
    time interval $\Delta t=0.1$. (a) Full range of $m$; (b) close-up of the
    transition region on a logarithmic scale.}
\end{figure}

Let us first apply the angle test to estimate the inertial manifold
dimension. Figure~\ref{fig:landstu-minang} shows the minimum angles between
tangent subspaces computed along trajectories of different lengths $L$, as
indicated in the legend. Panel (a) shows the dependence over the full range of
$m$, while panel (b) provides a close-up of the transition region on a
logarithmic scale.  The first clear indication that the minimum angle is bounded
away from zero is observed at $m=30$.  For most values of $m<30$, the minimum
observed angles tend to decrease as the trajectory length $L$ increases.  In
contrast, at $m=30$, the three curves corresponding to different trajectory
lengths nearly coincide. According to the hyperbolic isolation hypothesis, this
value provides an estimate of the inertial manifold dimension.

Note, however, that $m=28$ is also a plausible candidate for the inertial
manifold dimension. Although the minimum angle at $m=28$ is small, it remains
nearly unchanged when the trajectory length is increased from $3.2\times10^5$ to
$10^6$.  Moreover, the subsequent decrease in the minimum angle at $m=29$ is
consistent with the pairwise organization of Lyapunov modes clearly observed for
$m\geq30$. This suggests that the inertial manifold dimension may actually be
$28$ rather than $30$. As we will see below, the analysis of the
scaling~\eqref{eq:goal-scaling} leads to a similar ambiguity. Distinguishing
between these two estimates with greater confidence would require substantially
more extensive computations, which are beyond the scope of the present study.

Note the approximate symmetry of the minimum angle curve in
Fig.~\ref{fig:landstu-minang}(a).  A similar separation of modes at both ends of
the Lyapunov spectrum was reported for a spatially discretized complex
Ginzburg--Landau equation in Ref.~\cite{StrictFussy}. In our case, the symmetry
may be related to the symmetric distribution of spectral gaps of the discrete
Laplacian. These gaps are small at both ends of the spectrum and become larger
towards its center, which may account for the different degrees of separation of
the tangent subspaces.

Another notable feature is the alternation of large and small minimum angles at
even and odd values of $m$, respectively. This behavior is consistent with the
pairwise organization of the modes of the diffusion operator, arising from the
two real components of each complex spatial mode.

\begin{figure}
  \centering
  \includegraphics{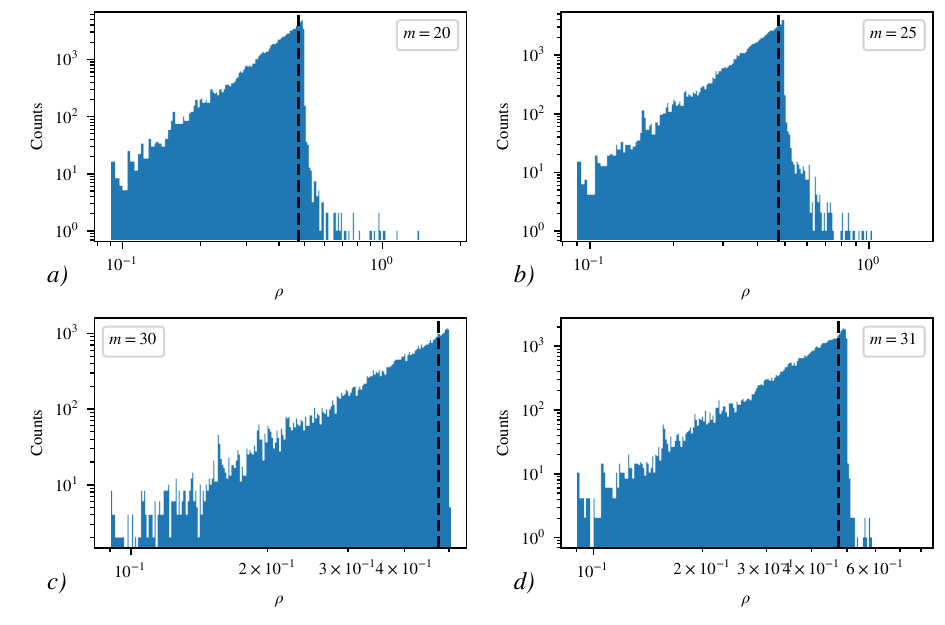}
  \caption{\label{fig:landstu-rhohist}Histograms of $\rho$ for pairs of
    trajectory states with $r<r_{\text{max}}=0.5$: (a) $m=20$, (b) $m=25$, (c)
    $m=30$, and (d) $m=31$.  The histograms are plotted on a log-log scale.  The
    vertical dashed lines indicate the cutoff
    $\rho_{\text{max}}=0.95\,r_{\text{max}}$.}
\end{figure}

To perform the two-point test for the Stuart-Landau chain, we consider two
trajectory states to be close if their distance $r$ is less than
$r_{\text{max}}=0.5$.  Examples of the corresponding distributions of $\rho$ for
several values of $m$ are shown on a log-log scale in
Fig.~\ref{fig:landstu-rhohist}.  The distributions exhibit a characteristic
shape: a power-law region at small $\rho$, followed by a sharp drop near
$\rho=r_{\text{max}}$.  The power-law behavior at small $\rho$ was discussed
above.  The maxima of the distributions are close to $r_{\text{max}}$, and no
systematic deviations from the power law are observed before the sharp drop.
This suggests that the chosen value of $r_{\text{max}}$ is sufficiently small to
retain a well-defined power-law region extending almost to the cutoff.

The presence of a tail at $\rho>r_{\text{max}}$ is due to the oblique projection
used to obtain $\longitdev_1$ from the displacement vector $\deltavecx_1$.  For
an orthogonal projection, $\rho$ could never exceed $r$.  For an oblique
projection, however, the projection length can exceed $r$, depending on the
relative orientations of the subspaces $\espace_0$ and $\fspace_0$ and on the
direction of the displacement vector.  Note that at $m=30$, where the minimum
angle between the subspaces appears to be bounded away from zero
[Fig.~\ref{fig:landstu-minang}(b)], the tail of the distribution almost
disappears.  The tail reappears at $m=31$, where small angles between the
subspaces are again observed.  This behavior is consistent with the
amplification of displacement vectors by oblique projections when the angle
between the subspaces is small.

We find that the results of the two-point test are in good agreement with those
of the angle test when only the power-law region of the distribution is
considered.  In principle, a power law can be fitted to the distribution at
small $\rho$, and a cutoff $\rho_{\text{max}}=\rho_{\text{max}}(m)$ can be
determined separately for each $m$ as the value at which the distribution starts
to deviate noticeably from the fit.  For simplicity, however, we use a common
cutoff slightly smaller than $r_{\text{max}}$ to avoid the transition region
near the maximum of the distribution.  For the Stuart-Landau chain, we set
\begin{equation}
  \label{eq:landstu-rho-max}
  \rho_{\text{max}} = 0.95\,r_{\text{max}},
  \qquad
  r_{\text{max}} = 0.5,
\end{equation}
and analyze the scaling~\eqref{eq:goal-scaling} for $\rho<\rho_{\text{max}}$ at
all trial dimensions $m$.

The restriction to the power-law region may be related to the simplified
implementation of the two-point test used here, in which data from all reference
states are pooled together.  By excluding the tail of the distribution, we may
discard pairs of states associated with less typical local geometric
configurations.  Clarifying this issue would require a more detailed analysis of
the scaling~\eqref{eq:goal-scaling} at individual reference states, which we
leave for future work.

\begin{figure}
  \centering
  \includegraphics{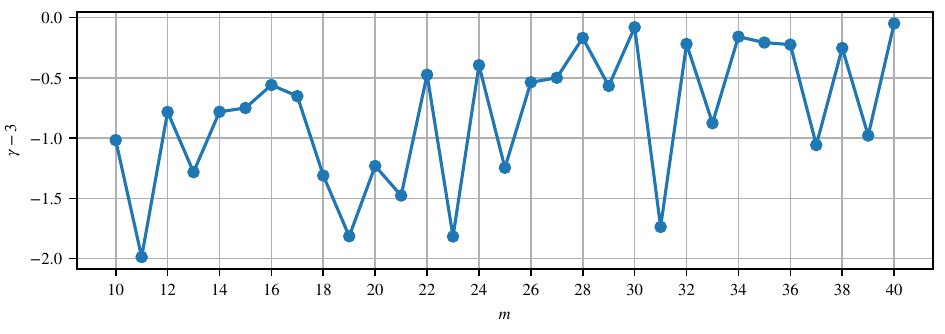}
  \caption{\label{fig:landstu-gamma}Results of the two-point test for the
    Stuart-Landau chain. The deviation of the scaling exponent from its
    theoretically expected value of $3$ is plotted as a function of the trial
    dimension $m$. The values $m=28$ and $m=30$ emerge as candidates for the
    inertial manifold dimension, in agreement with the results of the angle
    test.}
\end{figure}

Figure~\ref{fig:landstu-gamma} shows the results of the two-point test for
the Stuart-Landau chain. The deviation of the scaling exponent from its
theoretically expected value, $\gamma-3$, is plotted as a function of the trial
dimension $m$.  At $m=30$, the scaling exponent comes particularly close to $3$,
suggesting an inertial manifold dimension of $30$.  This estimate agrees with
that obtained above using the angle test.

Note, however, that the scaling exponent is also close to $3$ at $m=28$, while a
noticeably larger deviation is observed at $m=29$. This behavior is consistent
with the results of the angle test, which also suggests $m=28$ as an alternative
estimate of the inertial manifold dimension.  Furthermore, for $m>30$, large
deviations from cubic scaling occur predominantly at odd values of $m$,
consistent with the pairwise organization of Lyapunov modes discussed above.

Thus, the two-point test reproduces not only the main estimate of the inertial
manifold dimension obtained using the angle test but also the ambiguity between
$m=28$ and $m=30$ and the characteristic features associated with the pairwise
organization of Lyapunov modes.

\subsection{Chain of van der Pol oscillators}

We next consider a chain of diffusively coupled van der Pol oscillators. The
dynamics of coupled van der Pol systems in chain configurations has been
studied, for example, in Ref.~\cite{Kaschenko2021}.  In our case, the local
dynamics of the chain~\eqref{eq:generic-form} is governed by
\begin{equation}
  \label{eq:vdp-local}
  \begin{aligned}
    \dot x_n &= y_n,\\
    \dot y_n &= (\mu-x_n^2)y_n-\omega^2 x_n.
  \end{aligned}
\end{equation}
The coupling matrix is chosen as
\begin{equation}
  \label{eq:s-matrix-vdp}
  \mat S =
  \begin{pmatrix}
    1 & 1 \\
    1 & 1
  \end{pmatrix}.
\end{equation}
Unlike the coupling matrix of the Stuart-Landau chain, this matrix is singular,
with eigenvalues $0$ and $2$.  Thus, diffusion acts directly on only one linear
combination of the local dynamical variables.

We set $\mu=0.5$, $\omega=1$, and $\varepsilon=20$.  The initial conditions are
generated as described in Sec.~\ref{sec:chain-init-cond} with $s_0=4$.

\begin{figure}
  \centering
  \includegraphics{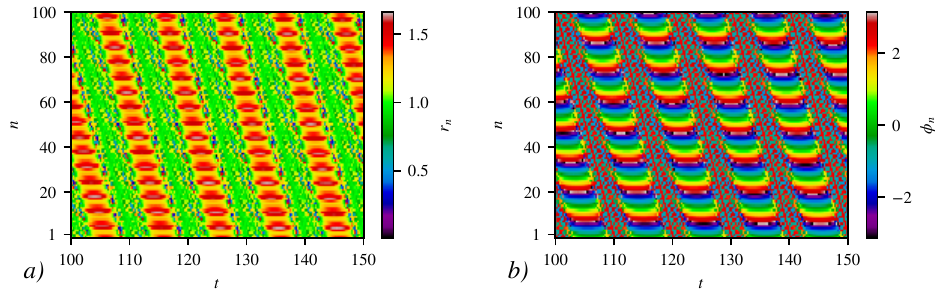}
  \caption{\label{fig:vdp-sptm}Spatiotemporal diagrams for the van der Pol
    chain: (a) amplitude $r_n=\sqrt{x_n^2+y_n^2}$; (b) phase
    $\phi_n=\operatorname{atan2}(y_n,x_n)$.}
\end{figure}

As in the Stuart-Landau chain, the individual van der Pol oscillators exhibit
stable limit-cycle dynamics.  The spatiotemporal diagrams in
Fig.~\ref{fig:vdp-sptm} show wave patterns propagating along the chain, which
alternate with regions of less regular oscillations with amplitudes fluctuating
around $r_n=1$.

\begin{figure}
  \centering
  \includegraphics{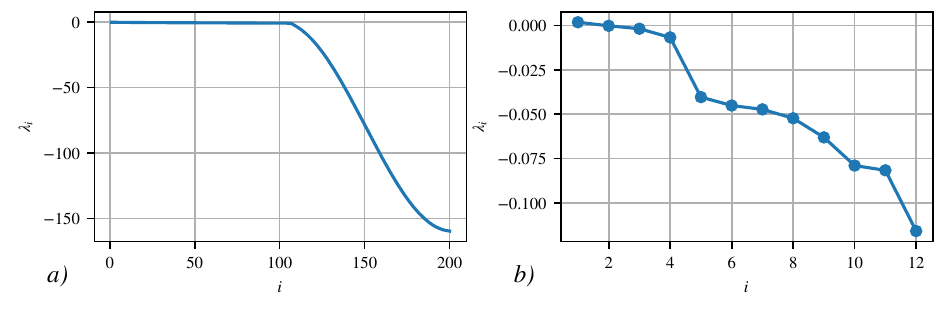}
  \caption{\label{fig:vdp-lyap}Lyapunov spectrum of the van der Pol chain: (a)
    all 200 exponents; (b) the 12 largest exponents.  The Kaplan--Yorke dimension
    is $D_{\text{KY}}=2.946$.}
\end{figure}

Despite the apparent regularity of the spatiotemporal patterns, the dynamics of
the chain is chaotic, as indicated by the positive largest Lyapunov exponent.
Figure~\ref{fig:vdp-lyap}(a) shows the full Lyapunov spectrum, while
Fig.~\ref{fig:vdp-lyap}(b) shows the 12 largest exponents.  The Kaplan--Yorke
dimension of the chaotic attractor is $D_{\text{KY}}=2.946$.

Note that the Lyapunov spectrum consists of two distinct groups of exponents:
approximately $N$ exponents with relatively small absolute values and the
remaining strongly negative exponents. This structure appears to reflect the
spectral properties of the diffusion operator, which has $N$ zero and $N$
negative eigenvalues due to the singularity of the coupling
matrix~\eqref{eq:s-matrix-vdp}.

\begin{figure}
  \centering
  \includegraphics{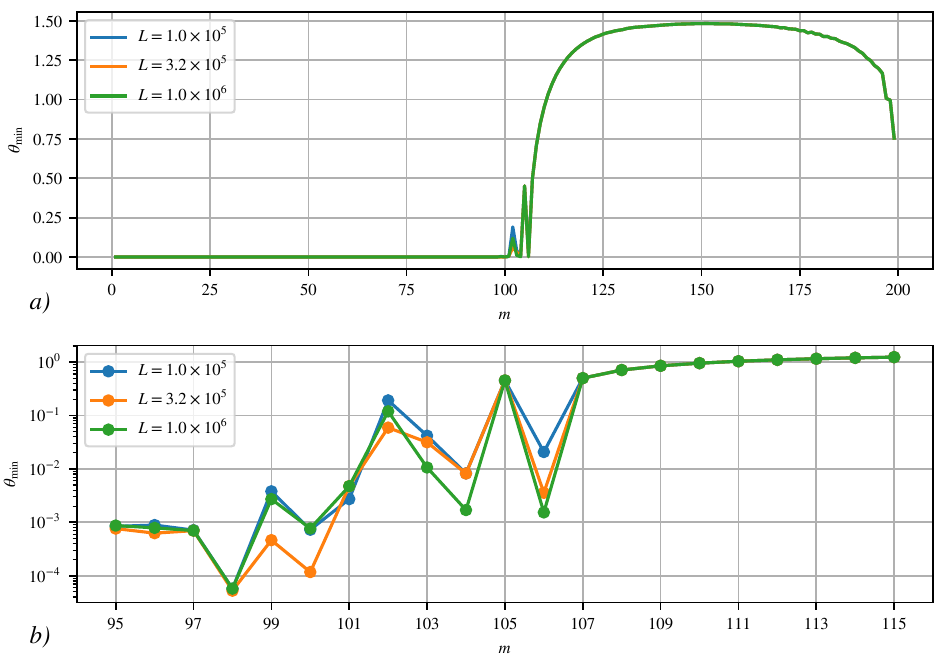}
  \caption{\label{fig:vdp-minang}Minimum angles between tangent subspaces as
    functions of the splitting dimension $m$ for the van der Pol chain. The
    curves correspond to three different trajectory lengths $L\Delta t$, where
    $L$ denotes the number of tested trajectory points and $\Delta t=0.1$ is the
    interval of the points sampling. (a) Full range of $m$; (b) close-up of the
    transition region on a logarithmic scale.}
\end{figure}

The results of the angle test for the van der Pol
chain~\eqref{eq:generic-form},~\eqref{eq:vdp-local} are shown in
Fig.~\ref{fig:vdp-minang}. The first clear indication that the minimum angle is
bounded away from zero is observed at $m=105$.  At this value of $m$, the three
curves corresponding to different trajectory lengths nearly coincide. At
$m=106$, the minimum angle decreases sharply and again shows a strong dependence
on the trajectory length. For $m\geq107$, the minimum angles are relatively
large and show almost no dependence on the trajectory length.

Note also the absence of the symmetry of the minimum angle curve in
Fig.~\ref{fig:vdp-minang}(a) observed for the Stuart-Landau chain in
Fig.~\ref{fig:landstu-minang}(a).  This asymmetry is consistent with the
asymmetric spectrum of the diffusion operator discussed above.

To perform the two-point test, we first collect pairs of nearby states on the
attractor. For the van der Pol chain, we set the distance cutoff to
$r_{\text{max}}=0.3$. This value provides a compromise between keeping the
distances small and collecting a sufficient number of pairs. As in the case of
the Stuart-Landau chain, for further analysis we retain only pairs with
$\rho<\rho_{\text{max}}$, where
\begin{equation}
  \label{eq:vdp-rho-max}
  \rho_{\text{max}} = 0.95\,r_{\text{max}},
  \qquad
  r_{\text{max}} = 0.3.
\end{equation}
We do not show the distributions of $\rho$ for the van der Pol chain, since they
are qualitatively similar to those obtained for the Stuart-Landau chain
(Fig.~\ref{fig:landstu-rhohist}).  In particular, they follow a power law within
the selected range of $\rho$.

\begin{figure}
  \centering
  \includegraphics{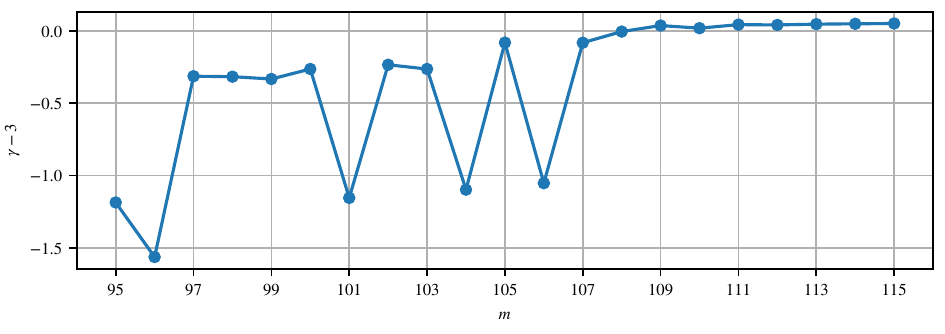}
  \caption{\label{fig:vdp-gamma}Results of the two-point test for the van
    der Pol chain. The deviation of the scaling exponent from $3$ is plotted as
    a function of the trial dimension $m$. The value $m=105$ emerges as a
    candidate for the inertial manifold dimension, in agreement with the results
    of the angle test (Fig.~\ref{fig:vdp-minang}).}
\end{figure}

The results of the two-point test for the van der Pol chain are shown in
Fig.~\ref{fig:vdp-gamma}. At $m=105$, the scaling exponent comes
particularly close to the theoretically expected value of $3$, suggesting an
inertial manifold dimension of $105$. This estimate agrees with that obtained
using the angle test (Fig.~\ref{fig:vdp-minang}).

Moreover, the two-point test reproduces the characteristic features observed in
the angle test at neighboring values of $m$. In particular, the scaling exponent
deviates strongly from $3$ at $m=106$ and returns close to this value at
$m=107$.  For $m\geq108$, the scaling exponent remains close to $3$.  Thus, the
two tests agree not only in their estimates of the inertial manifold dimension
but also in the qualitative behavior of the corresponding diagnostic quantities
near this dimension.

\subsection{Chain of Brusselator oscillators}

We next consider a chain of diffusively coupled Brusselator oscillators. This
chain is a spatially discrete version of the Brusselator reaction--diffusion
system, which is known to exhibit spatiotemporal
chaos~\cite{DellerErneuxBayliss1991}. The local dynamics of the
chain~\eqref{eq:generic-form} is governed by
\begin{equation}
  \label{eq:brusselator-local}
  \begin{aligned}
    \dot x_n &= A-(B+1)x_n+x_n^2y_n,\\
    \dot y_n &= Bx_n-x_n^2y_n.
  \end{aligned}
\end{equation}
The coupling matrix is chosen as
\begin{equation}
  \label{eq:s-matrix-brusselator}
  \mat S =
  \begin{pmatrix}
    0.6 & 0 \\
    0 & 1
  \end{pmatrix}.
\end{equation}
We set $A=3$, $B=11$, and $\varepsilon=20$.  The initial conditions are
generated as described in Sec.~\ref{sec:chain-init-cond} with $s_0=19$.

\begin{figure}
  \centering
  \includegraphics{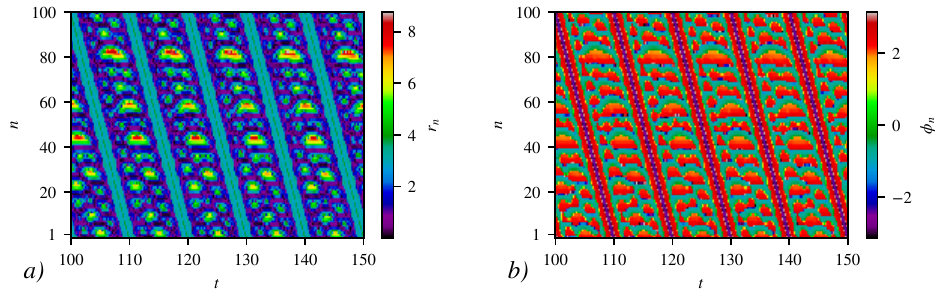}
  \caption{\label{fig:brusselator-sptm}Spatiotemporal diagrams for the
    Brusselator chain: (a) amplitude $r_n$; (b) phase $\phi_n$. Both quantities
    are defined relative to the equilibrium point of the individual oscillator
    according to Eq.~\eqref{eq:brusselator-polar}.}
\end{figure}

As in the previous examples, the individual oscillators exhibit stable
limit-cycle dynamics. To visualize the spatiotemporal dynamics of the chain, we
introduce polar coordinates centered at the equilibrium point of the individual
oscillator,
\begin{equation}
  \label{eq:brusselator-equilibrium}
  x_*=A, \qquad y_*=\frac{B}{A}.
\end{equation}
The amplitude and phase are thus defined as
\begin{equation}
  \label{eq:brusselator-polar}
  \begin{aligned}
    r_n &= \sqrt{(x_n-x_*)^2+(y_n-y_*)^2},\\
    \phi_n &= \operatorname{atan2}(y_n-y_*,x_n-x_*).
  \end{aligned}
\end{equation}
The spatiotemporal diagrams in Fig.~\ref{fig:brusselator-sptm} reveal
propagating wave-like structures and localized amplitude maxima that recur with
slight irregularities.

\begin{figure}
  \centering
  \includegraphics{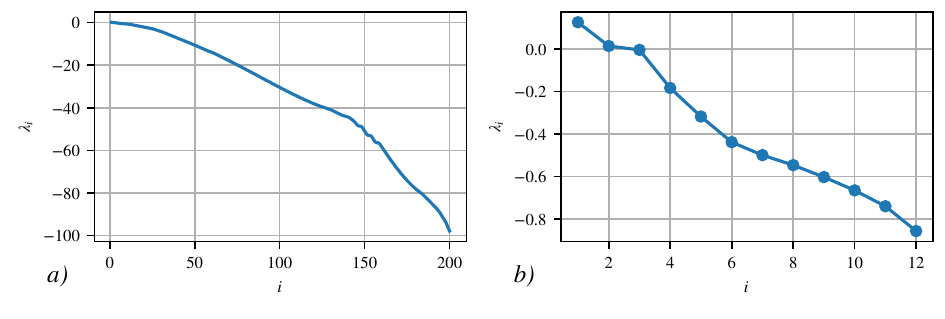}
  \caption{\label{fig:brusselator-lyap}Lyapunov spectrum of the Brusselator
    chain: (a) all 200 exponents; (b) the 12 largest exponents. The Kaplan--Yorke
    dimension is $D_{\text{KY}}=3.750$.}
\end{figure}

Despite this apparent spatiotemporal regularity, the dynamics of the chain is
chaotic, as indicated by the positive largest Lyapunov
exponent. Figure~\ref{fig:brusselator-lyap}(a) shows the full Lyapunov spectrum,
while Fig.~\ref{fig:brusselator-lyap}(b) shows the 12 largest exponents.  The
Kaplan--Yorke dimension of the chaotic attractor is $D_{\text{KY}}=3.750$.

We collect pairs of trajectory states for the two-point test following the same
procedure as above, with
\begin{equation}
  \label{eq:brusselator-rho-max}
  \rho_{\text{max}} = 0.95\,r_{\text{max}},
  \qquad
  r_{\text{max}} = 1.5.
\end{equation}
The distributions of $\rho$ again follow a power law within the selected range
of $\rho$.

\begin{figure}
  \centering
  \includegraphics{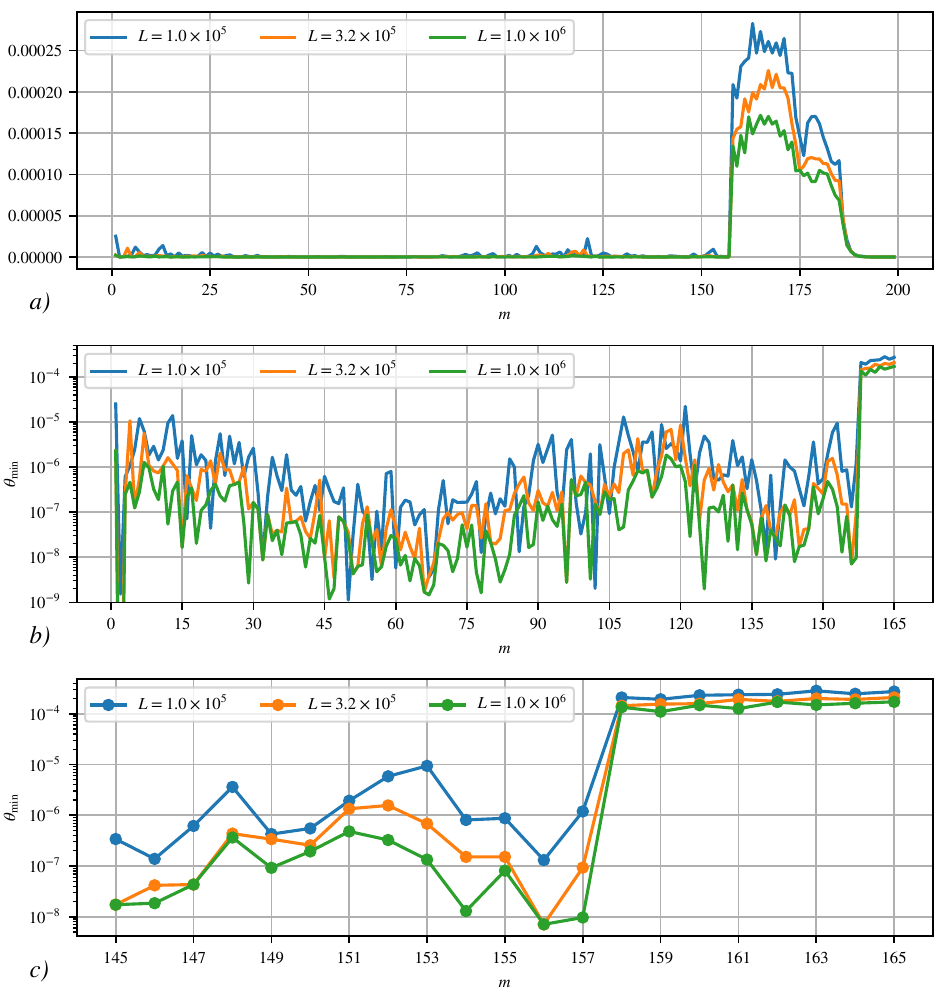}
  \caption{\label{fig:brusselator-minang}Minimum angles between tangent
    subspaces as functions of the splitting dimension $m$ for the Brusselator
    chain.  The curves correspond to three different trajectory lengths
    $L\Delta t$, where $\Delta t=0.1$. (a) Full range of $m$ on a linear scale;
    (b) extended view of the region preceding the transition, with a logarithmic
    vertical axis; (c) close-up of the transition region on a logarithmic
    scale. The transition at $m=158$ provides an estimate of the inertial
    manifold dimension.}
\end{figure}

\begin{figure}
  \centering
  \includegraphics{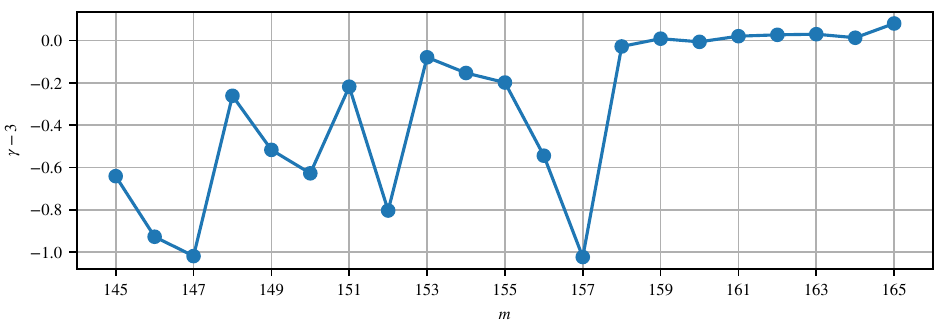}
  \caption{\label{fig:brusselator-gamma}Results of the two-point test for the
    Brusselator chain. The deviation of the scaling exponent from $3$ is plotted
    as a function of the trial dimension $m$. The transition to nearly cubic
    scaling at $m=158$ agrees with the estimate of the inertial manifold
    dimension obtained using the angle test.}
\end{figure}

Figures~\ref{fig:brusselator-minang} and \ref{fig:brusselator-gamma} show the
results of the angle test and the two-point test, respectively.
Figure~\ref{fig:brusselator-minang} shows the minimum angle curves over
different ranges of $m$ for three trajectory lengths. As seen in panel (a), the
region of primary interest is $m>150$, where a pronounced change in the behavior
of the curves occurs. Several small peaks are also observed at $m<150$. However,
the logarithmic scale in panel (b) reveals that many of these peaks decrease
substantially as the trajectory length increases, suggesting that they may be
finite-sampling effects.

A closer view of the transition region is provided in panel (c). At $m=158$, the
minimum angle increases by several orders of magnitude, and its dependence on
the trajectory length becomes considerably weaker. This behavior suggests an
inertial manifold dimension of $158$.

Note that, unlike in the previous examples, the minimum angles remain very
small, of the order of $10^{-4}$, even beyond the transition at $m=158$. Thus,
in this case, the inertial manifold dimension is estimated primarily from the
sharp increase in the minimum angles and the reduced dependence of these angles
on the trajectory length, rather than from their absolute values.

The deviation of the scaling exponent $\gamma$ from $3$, obtained using the
two-point test, is shown in Fig.~\ref{fig:brusselator-gamma}.  Although the
scaling exponent comes close to $3$ at $m=153$, it deviates from this value
again as $m$ increases.  In contrast, at $m=158$, a sharp transition to nearly
cubic scaling occurs, and the scaling exponent remains close to $3$ for all
larger values of $m$ considered here. This suggests an inertial manifold
dimension of $158$, in agreement with the estimate obtained using the angle
test.

\section{\label{sec:conclusion}Conclusion}

We have developed a two-point test for estimating the dimension of inertial
manifolds in chaotic dynamical systems. Unlike the angle test, which examines
the separation of Lyapunov subspaces in tangent space, the proposed test
examines the consistency of these subspaces with the local nonlinear geometry of
the attractor. By accounting for the variation of the tangent space between two
nearby trajectory states, the test eliminates the leading quadratic contribution
to the deviation from the tangent space. The resulting residual is expected to
scale cubically with the distance between the states if the underlying manifold
is sufficiently smooth.

The proposed test has been applied to three chaotic reaction-diffusion chains:
Stuart-Landau oscillators, van der Pol oscillators, and Brusselators. In all
three cases, the results are in good agreement with those of the angle test.
The estimated inertial manifold dimensions are $30$, $105$, and $158$,
respectively. For the Stuart-Landau chain, both tests also identify $28$ as a
plausible alternative estimate.  Remarkably, the two-point test reproduces not
only the dimension estimates but also characteristic variations of the
diagnostic quantities at neighboring trial dimensions. Good agreement is
observed even for the Brusselator chain, where the minimum angles between the
Lyapunov subspaces are very small.

A comparison of the three systems reveals substantial differences between the
Kaplan-Yorke dimensions of the attractors and the estimated inertial manifold
dimensions.  While the former are $5.824$, $2.946$, and $3.750$, respectively,
the latter differ by more than a factor of five.  Although all three diffusion
operators are self-adjoint, they have different spectral properties. In
particular, the largest inertial manifold dimension is observed for the
Brusselator chain, whose diffusion operator is nonsingular.  Thus, neither a low
attractor dimension nor a nonsingular diffusion operator necessarily implies a
low-dimensional inertial manifold. The interplay between local nonlinear
dynamics and diffusive coupling appears to be essential for the separation of
Lyapunov modes.

Although the two-point test does not provide a rigorous proof of the existence
of an inertial manifold, it offers additional geometric evidence that
complements the angle test.  The combined application of the two tests provides
a more comprehensive numerical approach to investigating inertial manifolds in
chaotic dynamical systems.

\section*{Funding}

This work was supported by the Russian Science Foundation (grant
no. 25-11-20069).

\bibliographystyle{unsrt} 
\bibliography{im2ptest}

\end{document}